# Laser Spot Geometry Engineering for In-Situ Stoichiometry Tuning in Pulsed Laser Deposition

Jaewoo Lee[1,2], Jiwon Lee[1,2], Hyungmok Lee[1,2], Sungho Lee[1,2], Yeongdeuk Mun[3], Minjoon Lee[1,2], Hyoungjeen Jeen[3], Oi Lun Li[1,2], Kunmo Koo[1,2*] and Woo Jin Kim[1,2*]

*[1] School of Materials Science and Engineering, Pusan National University, 2, Busandaehak-ro-63-beon-gil, Busan, Geumjeong-gu, 46241 Republic of Korea*

*[2] Institute of Materials Technology, Pusan National University, 2, Busandaehak-ro-63-beon-gil, Busan, Geumjeong-gu, 46241 Republic of Korea*

*[3] Department of Physics, Pusan National University, 2, Busandaehak-ro-63-beon-gil, Busan, Geumjeong-gu, 46241 Republic of Korea*

[*]Correspondence to: (kunmo.koo@pusan.ac.kr, woojin@pusan.ac.kr)

# Abstract

Stoichiometry control in pulsed laser deposition of complex oxides remains a persistent challenge. Even small cation deviations critically alter physical properties. Here, laser spot geometry is shown to act as a continuously tunable stoichiometry parameter. Defined by spot area and optical delivery mode, it enables tuning without target exchange or changes to the gas environment. Real-time optical emission spectroscopy during $SrCuO_2$ growth reveals opposite Sr/Cu emission-ratio responses to increasing spot area in focus and image modes. The crystal structure and electronic structure of the deposited films follow the same trends. A collision-mediated plume transport simulation reproduces this inversion through the lateral lengths of the spot rather than its area. By coupling a tunable control knob (spot geometry) with a real-time compositional sensor (optical emission spectroscopy), this work establishes the key components for feedback-guided stoichiometry engineering in pulsed laser deposition.

# 1. Introduction

Precise stoichiometry control remains a central challenge in transition metal oxide thin films. Even small cation deviations can strongly modify lattice structure, defect chemistry, phase stability, and electronic functionality [1–18]. This sensitivity is especially pronounced in correlated oxides, where off-stoichiometry can drive a material between qualitatively distinct transport regimes [2,3]. For example, a cation imbalance shifts the carrier density of cuprates and infinite-layer nickelates and can suppress their superconductivity [4–8]. It also alters the magnetic order and transition temperatures of manganites, cobaltites, and ferrites [9–13]. Finally, cation nonstoichiometry can degrade device performance by increasing leakage and suppressing polarization in oxide ferroelectrics [14–17].

Exploiting these effects requires a growth method that precisely sets the cation ratio. Pulsed laser deposition (PLD) is widely used for complex oxide films, and its nonequilibrium, kinetically controlled growth offers several handles for tuning the cation ratio [19–22]. Among them, ablation and plume transport most strongly influence the cation ratio, through the coupled effects of fluence-dependent ablation and pressure-dependent scattering. The laser fluence sets the energy density at the target and thereby the initial kinetic energy of the ablated species [19,20,23–28]. The gas pressure in the chamber controls how often these species collide with gas molecules on their way to the substrate [22,24–29]. Because these collisions are mass-dependent, lighter and heavier cations are scattered to different extents and reach the substrate with different relative probabilities [24,28–31]. The degree of scattering also depends on each species' initial kinetic energy, which couples the two effects.

In practice, the two coupled effects are handled by fixing one and varying the other. The first approach fixes the oxygen partial pressure and varies the laser fluence. The goal is to find the fluence at which the film reproduces the target stoichiometry [20,23–28]. In the second, laser fluence is fixed, and the oxygen pressure is varied to adjust the mass-dependent scattering of the plume [25,28–34]. Both approaches, however, find the stoichiometric condition empirically [23,26,35,36]. Each requires a series of growth runs followed by ex-situ analysis of composition and structure, and the optimum must be found again whenever the target, chamber, or growth conditions change.

If the cation transfer could be monitored in real time during ablation and plume transport, much of this trial and error could be avoided, and film quality could be maintained from run to run. Such real-time monitoring has become the basis of closed-loop process control in modern thin-film technologies [37–39]. In semiconductor processing, optical emission spectroscopy (OES) has been widely used for plasma monitoring and endpoint detection in etching and deposition [37,38]. In oxide thin-film epitaxy, real-time reflection high-energy electron diffraction (RHEED) has been used to monitor growth modes and growth kinetics during PLD [22].

Building on these advances, stoichiometry control could benefit from a more focused pairing of control and sensing. In autonomous PLD, post-growth in-situ Raman spectroscopy has been used to evaluate the quality of $WSe_2$ films grown using two targets, with the results guiding subsequent growth conditions [39]. Machine-learning-assisted RHEED has also achieved feedback-controlled epitaxial growth during molecular beam epitaxy [40]. These approaches, however, explore many process variables together or rely on surface-structure feedback rather than on the cation composition itself [41]. A complementary strategy would use a single process parameter that shifts the cation ratio predictably from one stoichiometric target. This parameter would be paired with an in-situ signal that reflects changes in the relative cation balance during growth. Such a pairing could make composition tuning more direct and easier to interpret.

Here, we show that laser spot geometry, beyond setting the fluence, acts as a tunable parameter for cation stoichiometry in PLD from a single stoichiometric target. We vary the spot geometry at a fixed laser pulse energy, from a projected square spot in image mode to an elongated spot in focus mode. The fluence therefore changes together with the spot area and shape. Using infinite-layer $SrCuO_2$ as a model system whose electrical transport is acutely sensitive to the Sr/Cu cation ratio [6,42], we demonstrate that in-situ OES functions as a cation-selective real-time sensor. The Sr/Cu emission ratio responds in opposite directions to increasing spot area in the focus and image modes. The deposited films follow the same trends in their crystal structure, electronic structure, and electrical transport. A collision-mediated plume transport simulation indicates that the Sr/Cu ratio arriving at the substrate depends on the lateral lengths of the spot rather than on its area alone, reproducing the opposite trends of the two modes. Together, laser spot geometry as the actuator and in-situ OES as the sensor form the pairing outlined above, offering a practical route to stoichiometry-targeted complex oxide synthesis.

# 2. Results and Discussion

## 2.1. Laser spot-geometry-dependent change in plume dynamics

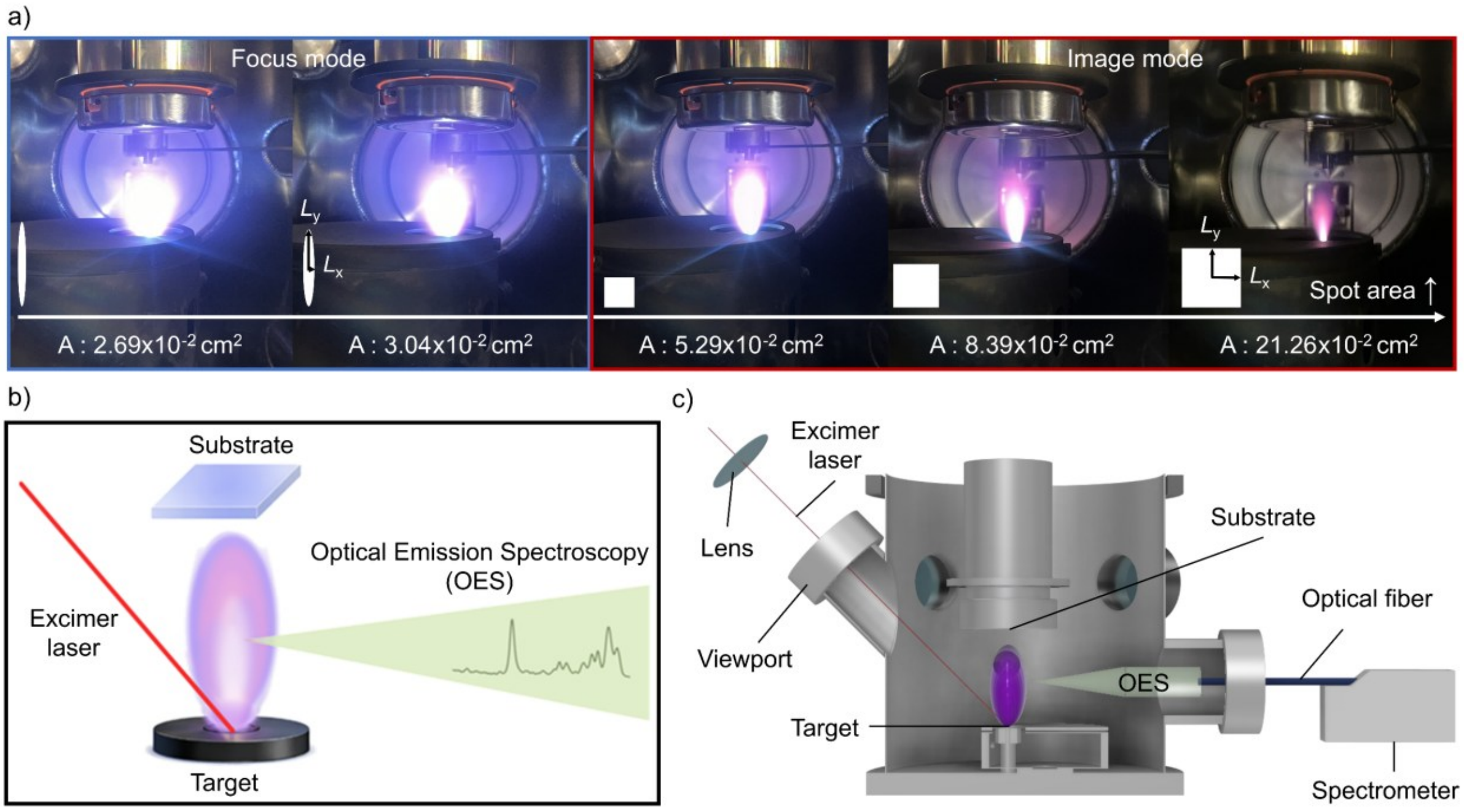

**Figure 1. Laser spot geometry control and in-situ optical emission spectroscopy (OES) monitoring during pulsed laser deposition (PLD)**. a) Photographs of plasma plumes generated under different laser spot areas, with spot area increasing from left to right. Adjusting the lens position yields two beam profiles: a focus mode (blue box), in which the beam is focused into an elongated elliptical spot, and an image mode (red box), in which a projected image of the aperture is formed on the target surface. $L_x$ and $L_y$ denote the horizontal and vertical half-lengths of the laser spot, respectively. The two beam profiles produce distinct plume morphologies. b) Schematic illustration of plasma plume generation and real-time OES monitoring during PLD. c) Experimental geometry of the PLD chamber for OES measurements, showing plasma emission collected through an optical viewport and transmitted through an optical fiber to a spectrometer.

We use laser spot geometry as a kinetic parameter to examine how the laser–target interaction governs plume evolution and species transport during PLD. In complex oxide growth, even small variations in ablation conditions can modify plasma formation, plume expansion, and the stoichiometry of the deposited film [23–27]. We therefore varied the laser spot geometry systematically while monitoring the plasma response in-situ, allowing beam condition, plume behavior, and film stoichiometry to be linked within a single experimental framework.

Laser spot geometry produces qualitatively distinct plume morphologies (Figure 1a). Both the spot area and the optical mode are set by the position of the lens in the laser beam path. When the lens is close to the chamber viewport, the beam is focused onto the target (focus mode). Moving the lens away from this position switches the beam to image mode. In the focus mode, the beam is compressed into an elongated elliptical spot on the target surface. In the image mode, the aperture shape is projected directly onto the target, producing a square spot with a different lateral geometry. As the spot area increases, the plume exhibits clear changes in brightness, lateral confinement, and vertical expansion in both modes [25,28–31]. These morphological differences indicate that the laser spot geometry modifies not only the irradiated area but also the early-stage ablation dynamics and plume-expansion kinetics. The laser spot therefore acts as a kinetic variable that governs the plasma state from the moment of ablation.

The laser pulse energy setting was maintained constant throughout these lens adjustments. Keeping this setting unchanged avoids the pulse-energy fluctuations that accompany changes in laser output, so the beam condition is varied through the optics alone. Changing the laser spot geometry modifies the lateral lengths and, depending on the optical mode, the aspect ratio of the irradiated region [19,21,25]. Because the spot area changes, the average fluence ($F = E_{\mathrm{pulse}}/A_{\mathrm{spot}}$) changes as well; thus, the effects of fluence and spot geometry are coupled rather than independent. Nevertheless, spot geometry can influence plume expansion and species-dependent angular distributions beyond what is specified by average fluence alone [21,25,29].

In-situ OES provides direct access to this spot-geometry-dependent plasma emission without disturbing the growth environment (Figure 1b,c). Plasma emission from the plume was collected through an optical viewport, transmitted through an optical fiber, and analyzed by a spectrometer in real time. This configuration enables wavelength-resolved monitoring of plasma emission under the same conditions used for film deposition. Because OES tracks the plume response continuously during growth, it can capture changes in species excitation and transport that would be invisible to post-deposition characterization alone. Acquiring OES spectra during film growth therefore allows systematic comparison of the plume response across different laser beam conditions.

Comparing beam conditions through OES requires a clear view of what the emission signal measures. Because optical emission intensity depends on both the excited-state population and the excitation conditions of emitting species, the OES signal should be interpreted as a plume-state indicator rather than a direct measure of absolute elemental flux [37,43]. Nevertheless, relative changes in emission intensity provide meaningful information on species-related plume emission when collection geometry and analysis procedure are held constant across all conditions [43]. These constraints are satisfied in this study, as all spectra were acquired under identical collection geometry and analyzed using the same fitting procedure. How the Sr/Cu emission ratio responds to increasing spot area, and whether this response is consistent or inverted across the two optical modes, is examined quantitatively in the following section.

## 2.2. Plasma plume analysis by optical emission spectroscopy

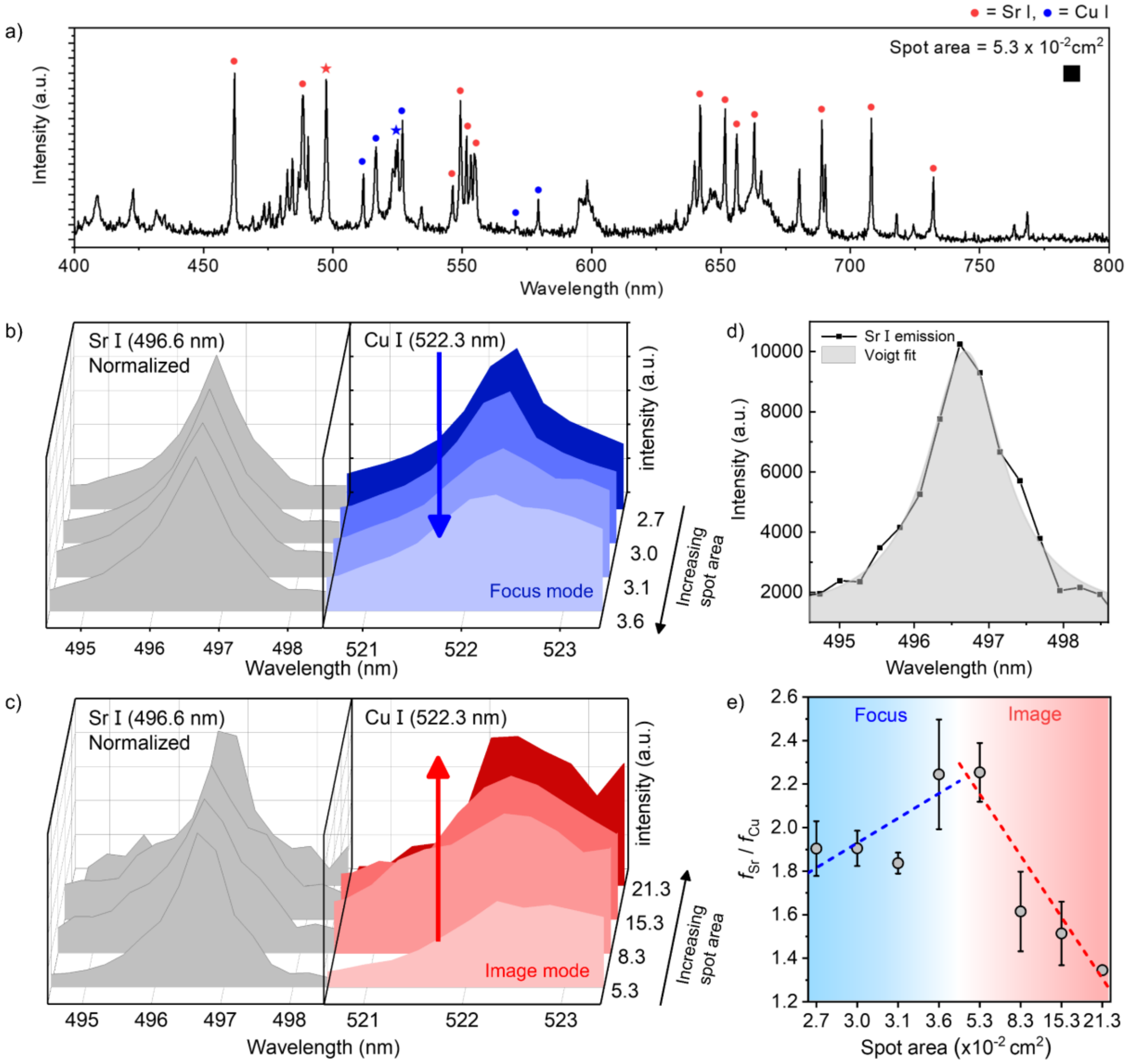

**Figure 2. Laser spot geometry dependence of the Sr/Cu emission ratio analyzed by optical emission spectroscopy (OES).** a) Representative OES spectrum of the plasma plume measured during pulsed laser deposition in image mode at a spot area of $5.3 \times 10^{-2}$ cm$^2$, showing emission lines from ablated species over the 400–800 nm wavelength range. b) Sr-normalized waterfall plots showing the Sr I (496.6 nm) and Cu I (522.3 nm) emission lines for different laser spot areas in the focus mode. c) Corresponding waterfall plots for different laser spot areas in the image mode. d) Representative Voigt fit of the Sr I emission line used to extract the integrated peak intensity. e) Spot-area dependence of the relative Sr/Cu emission ratio, $f_{Sr}/f_{Cu}$, calculated from the integrated intensities of the Sr I and Cu I peaks. The data are presented as mean ± standard deviation (SD) from at least ten independent deposition runs for each laser spot condition. The blue and red background regions indicate the focus and image modes, respectively, and the dashed lines are guides to the eye.

In-situ OES reveals that changing the laser spot geometry shifts the relative emission of Sr and Cu species in the plasma plume during $SrCuO_2$ growth. Here, spot area denotes the irradiated area $A_{\text{spot}}$ on the target. The spot has lateral lengths $2L_{\text{x}}$ and $2L_{\text{y}}$ along the two in-plane directions, where $L_{\text{x}}$ and $L_{\text{y}}$ are its half-lengths (Figure 1a). Together with the optical mode, the spot area and lateral lengths define the spot geometry. The full OES spectrum in Figure 2a was obtained in image mode with a spot area of $5.3 \times 10^{-2}$ $cm^2$. Spectra for the other spot geometries are shown in Section S1 (Supporting Information). Multiple emission lines from ablated species are observed across the 400–800 nm range, confirming the formation of a highly excited plasma plume. To compare the relative emission of Sr and Cu across laser spot geometries, we selected the peaks observed at 496.6 and 522.3 nm as representative Sr I and Cu I lines, respectively, based on the National Institute of Standards and Technology (NIST) Atomic Spectra Database [44]. Their relative intensities change systematically with spot area, indicating that the optical condition at the target modifies not only the overall plume brightness but also the relative population of Sr- and Cu-related emitting species (Figure 2b,c). This result shows that in-situ OES can monitor spot-geometry-dependent changes in the Sr/Cu emission ratio during PLD [43].

As the spot area increases, the relative Cu I emission intensity changes in opposite directions in the two optical modes. Figure 2b,c show waterfall plots of Sr-normalized spectra. In the focus mode, the Cu I emission at 522.3 nm weakens relative to Sr I as the spot area increases from $2.7 \times 10^{-2}$ to $3.6 \times 10^{-2}$ $cm^2$, indicating a growing Sr contribution to the plume (Figure 2b). In the image mode, the Cu I emission instead strengthens as the spot area increases from $5.3 \times 10^{-2}$ to $21.3 \times 10^{-2}$ $cm^2$, indicating a decreasing Sr contribution (Figure 2c).

Voigt peak fitting quantifies these opposite trends. Each emission line was fitted with a Voigt function, which accounts for the Doppler and collisional broadening common in laser-produced plasma spectra (Figure 2d) [45]. The ratio of the integrated peak intensities, $f_{\text{Sr}}/f_{\text{Cu}}$, serves as an emission-based descriptor of the cation balance in the plume. $f_{Sr}/f_{Cu}$ shows an overall increase with spot area in the focus mode and decreases in the image mode, confirming the trends seen in the waterfall plots (Figure 2e).

The opposite trends show that the plume composition is not set by spot area alone. Instead, they point to the lateral lengths of the spot, which the two modes change differently. In the image mode, the spot stays square, so $L_x$ and $L_y$ grow together with area. In the focus mode, the long half-length decreases from about 2.1 to 1.3 mm and the short half-length increases from about 0.4 to 0.9 mm as the area increases from $2.7 \times 10^{-2}$ to $3.6 \times 10^{-2}$ $cm^2$ (Figure 1a). In both modes, $f_{Sr}/f_{Cu}$ therefore decreases as the long half-length increases. A longer spot is expected to promote greater lateral spreading of the heavier Sr species [21,29–31,34]. Section 2.5 tests this lateral-length dependence by varying $L_x$ and $L_y$ independently in a plume transport simulation.

At fixed pulse energy and from a single target, laser spot geometry thus tunes the Sr/Cu balance of the plasma plume, and in-situ OES tracks this balance in real time (Figure 2e). This balance, however, is measured in the plume, not in the film. The species must still travel to the substrate and be incorporated into the growing lattice, and both steps can alter the cation ratio [31,34]. $f_{Sr}/f_{Cu}$ can therefore serve as a real-time indicator of film stoichiometry only if the film composition follows the same mode-dependent trends. Section 2.3 tests this by examining whether the crystal structure of the deposited $SrCuO_2$ films shifts in the same direction as the plume composition.

## 2.3. Structural characteristics of $SrCuO_2$ thin films

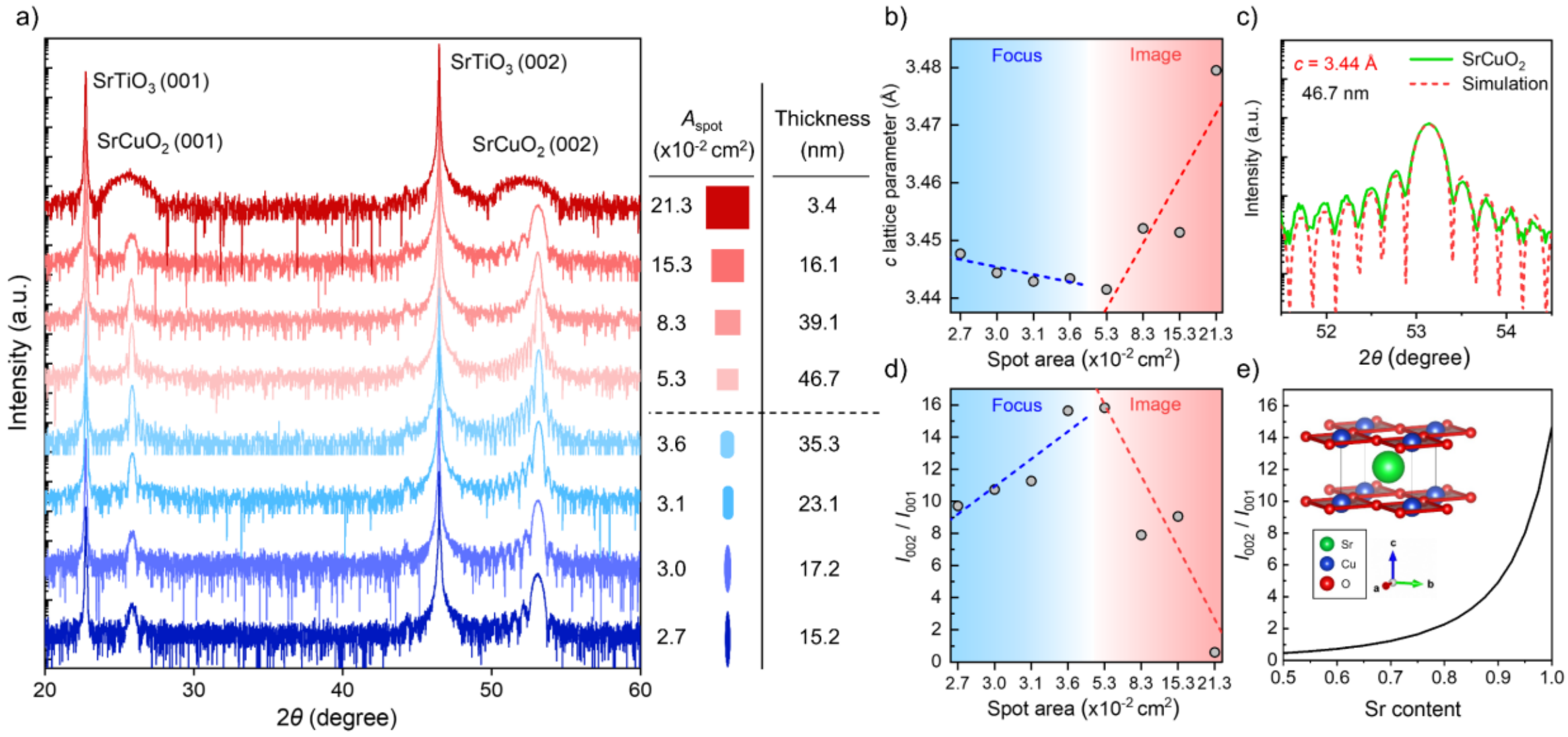

**Figure 3. X-ray diffraction (XRD) analysis of $SrCuO_2$ infinite-layer thin films grown with different laser spot areas.** a) XRD patterns of $SrCuO_2$ thin films grown with different laser spot areas during pulsed laser deposition. The spot area increases from bottom to top as indicated in the legend. The corresponding film thicknesses are also listed alongside the spot areas. Blue and red indicate the focus and image modes, respectively, with the dashed horizontal line separating the two modes. b) Extracted out-of-plane lattice parameter ($c$-axis) as a function of laser spot area. c) Representative peak fitting of the $SrCuO_2$ (002) reflection for the film grown with a spot area of $5.3 \times 10^{-2}$ $cm^2$, used to determine the lattice parameter. d) Diffraction intensity ratio, $I$ (002)/$I$ (001), of the thin films plotted as a function of laser spot area. e) Calculated $I$ (002)/$I$ (001) ratio as a function of Sr content, obtained from the crystal structure model of infinite-layer $SrCuO_2$ shown in the inset.

The crystal structure of the deposited $SrCuO_2$ films changes systematically with spot geometry and follows the Sr/Cu emission-ratio trends observed by OES. Infinite-layer $SrCuO_2$ has a tetragonal structure (space group $P4/mmm$) in which $CuO_2$ planes alternate with Sr layers along the $c$-axis, without apical oxygen (bulk $a$ = 3.93 Å and $c$ = 3.43 Å) [46,47]. The phase is metastable in bulk and is obtained either by high-pressure synthesis or by epitaxial stabilization on substrates such as $SrTiO_3$ [42,48]. In infinite-layer cuprates, even subtle variations in cation stoichiometry and epitaxial stabilization can strongly modify lattice parameters and diffraction characteristics [6,42,48,49]. The $c$-axis lattice parameter and the diffraction intensity ratio $I$ (002)/$I$ (001) therefore serve as structural indicators of relative Sr content: the (001) and (002) intensities depend on the scattering contrast between the Sr and $CuO_2$ layers, and the $c$-axis length responds to cation vacancies.

All films retain the infinite-layer $SrCuO_2$ phase across the spot-area range, yet their XRD peak positions and relative diffraction intensities vary systematically with deposition conditions. All samples show the $SrCuO_2$ (001) and (002) reflections alongside the $SrTiO_3$ substrate peaks (Figure 3a). Film thicknesses ranged from 3.4 to 46.7 nm, with variations attributed to growth rate differences depending on laser spot geometry. At the same time, the position and relative intensity of the $SrCuO_2$ peaks shift as the spot area changes, indicating that the films are not structurally identical despite sharing the same nominal phase. These variations change systematically within each optical mode. These mode-dependent structural differences therefore provide the crystallographic basis for linking the plume-composition changes observed in OES to the final film state.

The $c$-axis lattice parameter exhibits opposite overall trends with increasing spot area in the two optical modes (Figure 3b). The lattice parameter was determined by fitting the $SrCuO_2$ (002) reflection (Figure 3c). In the focus mode, $c$ decreases slightly from about 3.45 to 3.44 Å as the spot area increases from $2.7 \times 10^{-2}$ to $3.6 \times 10^{-2}$ $cm^2$. In the image mode, $c$ increases from its minimum of 3.44 Å at $5.3 \times 10^{-2}$ $cm^2$ to about 3.48 Å at $21.3 \times 10^{-2}$ $cm^2$. The $c$-axis lattice parameter reaches its minimum at the smallest image mode spot, where it is closest to the bulk value of about 3.43 Å. Because Sr deficiency expands the $c$-axis of $SrCuO_2$, a larger $c$ suggests a lower Sr content in the film [6,42,48]. Within each mode, $c$ is largest where $f_{Sr}/f_{Cu}$ is lowest (Figure 2e), at the smallest focus mode spot and the largest image mode spot (Figure 3b). The film structure therefore follows the same mode-dependent trends as the plume composition.

The intensity ratio $I$ (002)/$I$ (001) also shows opposite trends in the two optical modes (Figure 3d). It generally increases with spot area in the focus mode and decreases in the image mode. These trends match those of $f_{Sr}/f_{Cu}$ (Figure 2e). XRD simulations link this intensity ratio to the Sr content. We calculated XRD patterns in VESTA while varying the Sr occupancy of infinite-layer $SrCuO_2$, based on the Sr-deficiency-dependent structure reported by Norton *et al*. [6]. The calculated $I$ (002)/$I$ (001) rises sharply as the Sr occupancy approaches unity (Figure 3e). The decreasing ratio in the image mode is thus consistent with increasing Sr deficiency. The increasing ratio in the focus mode suggests a relative increase in Sr occupancy. Together, the OES and XRD results support a correlation between laser spot geometry, plume emission, and the cation stoichiometry of the films. $f_{Sr}/f_{Cu}$ may therefore serve as a qualitative real-time indicator of stoichiometry changes during growth.

# 2.4. Local structure, electronic structure, and electrical transport in $SrCuO_2$ thin films

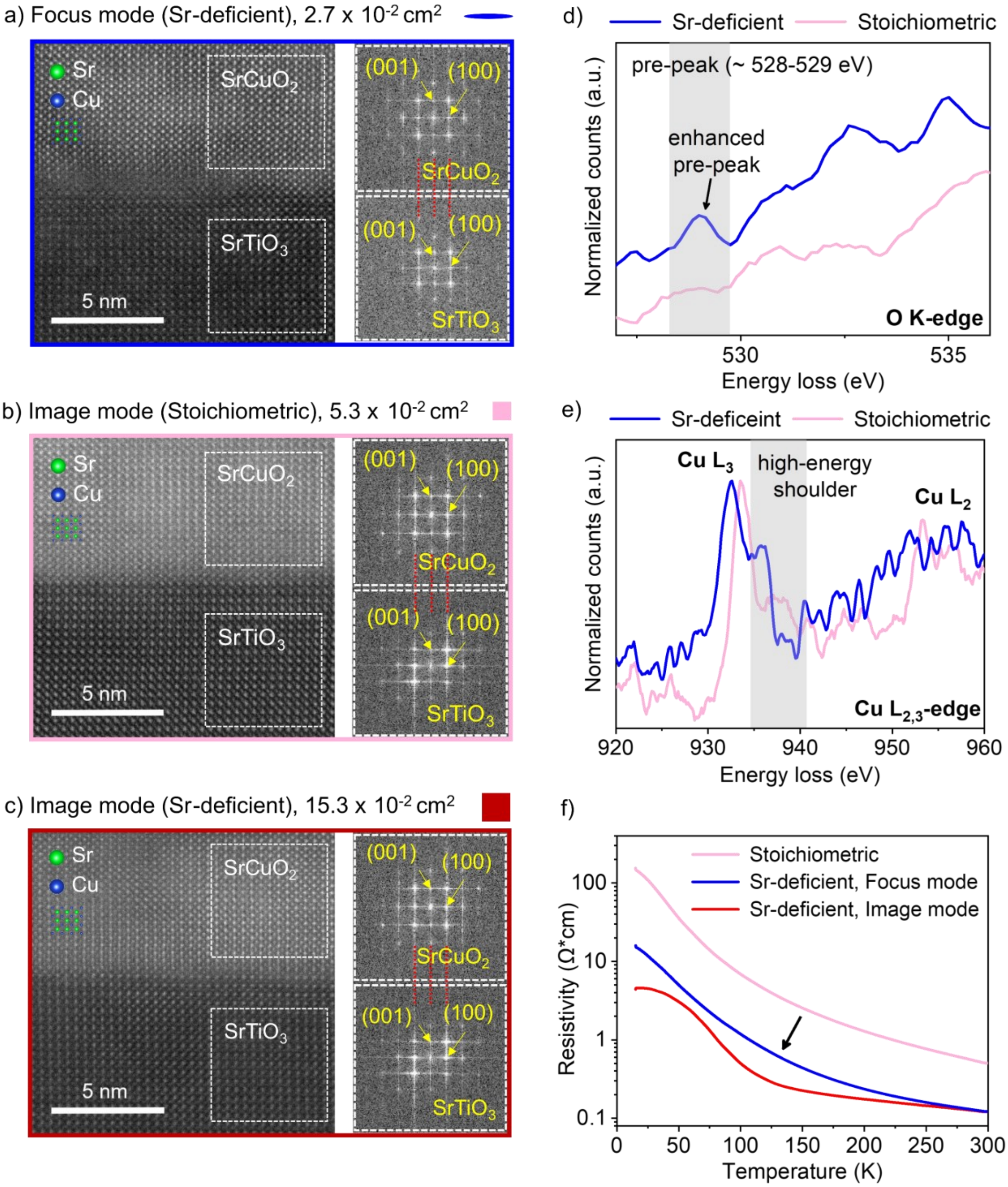

**Figure 4. Local structure, electronic structure, and electrical transport of $SrCuO_2$ thin films grown under different laser spot geometries.** a) Cross-sectional high-angle annular dark-field scanning transmission electron microscopy (HAADF-STEM) image and corresponding fast Fourier transform (FFT) patterns of a Sr-deficient film grown in focus mode. b) Corresponding analysis of a nearly stoichiometric film grown in image mode. c)

Corresponding analysis of a Sr-deficient film grown in image mode. The laser spot area for each growth condition is indicated at the top of panels. d) Normalized O K-edge electron energy-loss spectroscopy (EELS) spectra comparing the pre-peak intensity between the Sr-deficient focus mode film (blue) and the nearly stoichiometric image mode film (pink). e) Normalized Cu $L_{2,3}$-edge EELS spectra for the Sr-deficient focus mode film (blue) and the nearly stoichiometric image mode film (pink). f) Temperature-dependent resistivity of the three $SrCuO_2$ thin films shown in (a–c), measured from 15 to 300 K. The arrow indicates the decrease in resistivity associated with decreasing Sr content.

Cross-sectional scanning transmission electron microscopy (STEM) shows that the infinite-layer framework is preserved at the local scale across the full range of spot geometry. We examined three films that span the stoichiometry range. XRD suggests that the thin film grown in focus mode at $2.7 \times 10^{-2}$ $cm^2$ is Sr-deficient (Figure 4a). In image mode, the film grown at $5.3 \times 10^{-2}$ $cm^2$ is nearly stoichiometric (Figure 4b), whereas the film grown at $15.3 \times 10^{-2}$ $cm^2$ is Sr-deficient (Figure 4c). All three films show sharp film–substrate interfaces and clearly resolved lattice fringes. Complementary low-magnification transmission electron microscopy (TEM) images further show continuous $SrCuO_2$ layers and uniform film–substrate interfaces over wider observed regions (Section S2, Supporting Information). The fast Fourier transform (FFT) images from all three films show good in-plane lattice alignment between the film and substrate, consistent with an epitaxial relationship (Figure 4a–c).

Electron energy-loss spectroscopy (EELS) was used to examine the associated electronic structure changes. Sr deficiency induced by spot geometry enhances the hole-related spectral weight in the O K-edge, indicating an increase in hole concentration in the Cu–O network. As shown in Figure 4d, the O K-edge pre-peak near 528–529 eV is more pronounced in the Sr-deficient film than in the nearly stoichiometric reference. This pre-peak feature is associated with unoccupied O 2*p* states hybridized with Cu 3*d* orbitals and reflects transitions into hole-related states in the $CuO_2$ plane [50,51]. Its enhancement is commonly interpreted as a signature of doped holes with Zhang–Rice singlet character in cuprate systems, reflecting increased spectral weight transfer into the ligand-hole channel [51,52]. This result is consistent with increased hole doping in the infinite-layer $CuO_2$ plane under Sr-deficient growth conditions.

The Cu $L_{2,3}$-edge spectra provide complementary evidence that the local Cu–O electronic environment is modified consistently with the hole-doped character inferred from the O K-edge. The Sr-deficient film exhibits enhanced spectral weight in the shoulder region on the high-energy side of the Cu $L_3$ main peak, relative to the nearly stoichiometric reference (Figure 4e). This shoulder feature is attributed to ligand-hole states with $3d^9\underline{L}$ character, where $\underline{L}$ denotes a hole on the oxygen ligand surrounding the Cu center [51,52]. The observed spectral weight redistribution is therefore consistent with an increased population of Cu–O hybridized hole states, rather than a change localized on Cu sites alone. Complementary X-ray absorption spectroscopy (XAS) shows a weak shoulder peak near the Cu $L_3$ absorption edge in the Sr-deficient films (Section S3, Supporting Information). Taken together, the EELS and XAS results are consistent with enhanced hole-related electronic states in Sr-deficient films.

The temperature-dependent resistivity confirms that the electronic-structure modification induced by spot geometry is reflected in macroscopic transport behavior. In all films, the resistivity increases with decreasing temperature, consistent with the insulating ground state of infinite-layer $SrCuO_2$ [6,42]. However, the Sr-deficient films show systematically lower resistivity than the nearly stoichiometric film across the entire measured temperature range, consistent with enhanced hole carrier formation through Sr deficiency [6]. Of the two Sr-deficient films, the image mode film has the lower $I$ (002)/$I$ (001) ratio, indicating greater Sr deficiency, and also the lower resistivity (Figures 3d and 4f). This transport response is consistent with the hole-related electronic structure changes identified by EELS, linking local spectroscopic observations with macroscopic electrical properties.

## 2.5. Simulation of plasma plume dynamics in pulsed laser deposition

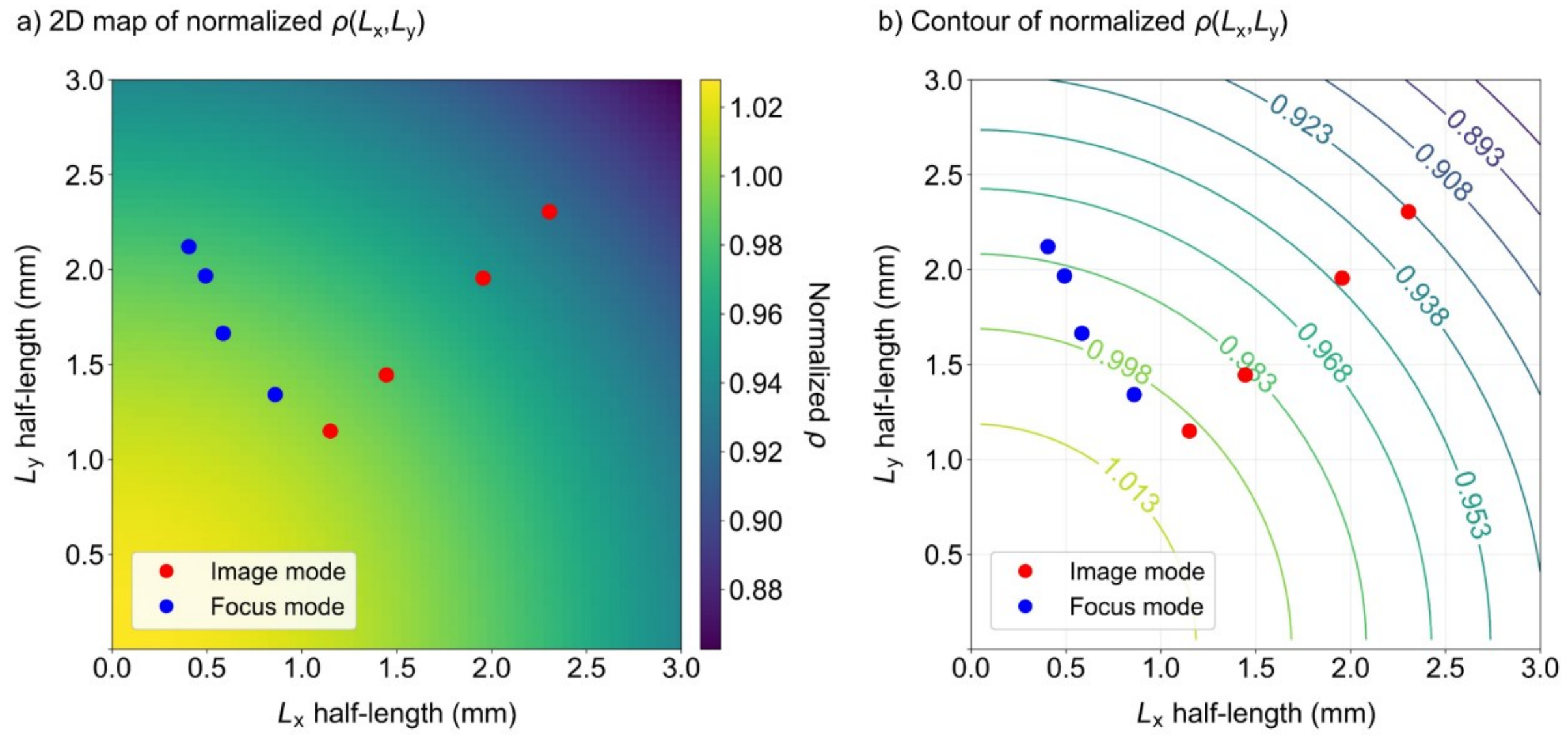

**Figure 5. Simulated Sr/Cu arrival ratio as a function of the lateral half-lengths of the laser spot.** The normalized Sr/Cu arrival ratio, $\rho^{norm}(L_x, L_y)$, was calculated from the time-integrated Sr and Cu arrival fluxes at the substrate using a collision-mediated plume transport model with fluence-dependent initial dispersion and a species-selective lateral spreading parameter. Here, $L_x$ and $L_y$ denote the two in-plane half-lengths of the laser spot, as defined in Figure 1a. The ratio was normalized to the reference condition at $L_x = L_y = 1.15$ mm (Section S4, Supporting Information). a) Two-dimensional map of $\rho^{norm}(L_x, L_y)$ as a function of spot half-lengths. b) Contour plot of the same dataset. In both panels, blue and red markers indicate the experimental lateral half-lengths in the focus and image modes, respectively.

A collision-mediated plume transport simulation examines whether the lateral lengths of the spot, rather than its area, set the Sr/Cu arrival ratio at the substrate. The model uses a separable in-plane source distribution with half-lengths $L_x$ and $L_y$ along the two in-plane directions, as defined in Figure 1a. The spot area used for the fluence calculation is $A_{spot} = 4L_xL_y$ for the square image mode spot and $A_{spot} = \pi L_xL_y$ for the elliptical focus mode spot. The incident fluence is $F = E_{pulse}/A_{spot}$, where $E_{pulse}$ is the laser pulse energy, and the initial velocity dispersion of both Sr and Cu was assumed to scale linearly with $F$ (Section S4, Supporting Information). Varying $L_x$ and $L_y$ independently in the model separates the effect of the lateral lengths from that of the spot area.

The simulation captures how Sr and Cu develop distinct substrate arrival distributions due to their different atomic masses and collision radii [33,34]. Within the collision-mediated spreading framework, each species undergoes elastic collisions with background molecules. The resulting time-dependent plume broadening is governed by the initial velocity dispersion, the hard-sphere collision frequency, and the mass-ratio-dependent momentum transfer coefficients [34]. Because Sr and Cu differ substantially in these collision parameters, their plume distributions evolve at different rates even under identical deposition conditions. The in-plane and out-of-plane distributions of each species are constructed from these collision parameters. The target-to-substrate distance (5 cm) and $O_2$ pressure (50 mTorr) are fixed at their experimental values. These distributions are then integrated over the same $5 \times 5$ $\mathrm{mm}^2$ substrate collection area for every spot condition to obtain the time-integrated Sr/Cu arrival ratio $\rho(L_\mathrm{x}, L_\mathrm{y})$.

Figure 5a maps the simulated Sr/Cu arrival ratio, normalized to the image mode reference spot ($L_\mathrm{x} = L_\mathrm{y} = 1.15$ mm) and denoted $\rho^{\mathrm{norm}}(L_\mathrm{x}, L_\mathrm{y})$. If $\rho^{\mathrm{norm}}$ depended only on the spot area, its contours would follow lines of constant area, which are hyperbolas ($L_\mathrm{x}L_\mathrm{y}$ = constant). Instead, the contours form nearly circular arcs around the origin (Figure 5b), showing that $\rho^{\mathrm{norm}}$ depends on $L_\mathrm{x}^2 + L_\mathrm{y}^2$, the overall extent of the spot. This dependence arises from the different lateral widths of the two species. In the model, the lateral spreading parameter $\alpha_{\mathrm{Sr}}$ gives Sr a narrow lateral distribution, while Cu retains a broad one. A larger spot widens the Sr distribution, so more Sr lands outside the $5 \times 5$ $\mathrm{mm}^2$ substrate, whereas the broad Cu distribution barely changes. This Sr loss grows with $L_\mathrm{x}^2 + L_\mathrm{y}^2$, so a long half-length lowers $\rho^{\mathrm{norm}}$ even when the other half-length is short (Section S4, Supporting Information).

Consequently, along the image mode series, $L_\mathrm{x}$ and $L_\mathrm{y}$ increase together, and $\rho^{\mathrm{norm}}$ decreases. In contrast, along the focus mode series, the long half-length decreases from about 2.1 to 1.3 mm as the area increases, and $\rho^{\mathrm{norm}}$ increases. The model therefore reproduces the opposite trends of the two modes, and the nearly circular contours suggest an important role of the spot half-lengths beyond spot area alone.

The simulation thus supports the importance of the long spot half-length proposed in Section 2.2. Because $\rho^{\mathrm{norm}}$ follows the overall extent of the spot, which for an elongated spot is set mainly by its long half-length, the same increase in spot area can raise or lower the Sr/Cu ratio depending on how the spot shape changes. The model is a relative framework with a phenomenological lateral spreading parameter for Sr, not a quantitative prediction of film composition. Within these model assumptions, it shows that the opposite trends of the two modes can follow from how the spot geometry shapes species-selective plume spreading [29,31,34].

## 3. Conclusion

Laser spot geometry, set by the lens position at a fixed pulse energy, enables fine control of cation stoichiometry in $SrCuO_2$ films grown by PLD. This approach uses a single target without changing the target composition or the gas environment. In-situ OES showed opposite Sr/Cu emission-ratio trends in real time, rising in the focus mode and falling in the image mode. The XRD results were consistent with these trends, as reflected in the $I$ (002)/$I$ (001) ratio and *c*-axis lattice parameter. Cross-sectional STEM confirmed that the epitaxial infinite-layer structure was preserved despite the stoichiometry changes. O K-edge and Cu $L_{2,3}$-edge EELS and Cu $L_{2,3}$-edge XAS showed enhanced hole-related spectral weight in the Sr-deficient films. Consistent with these local electronic-structure changes, the Sr-deficient films exhibited significantly lower resistivity at the macroscopic scale. A collision-mediated plume transport simulation qualitatively reproduced the opposite trends through the lateral lengths of the spot rather than its area. Together, these results demonstrate a consistent relationship between real-time OES monitoring, film stoichiometry, and the resulting structural and electronic properties.

Laser spot geometry complements conventional deposition parameters by providing a readily adjustable route to stoichiometry control from a single target. Looking ahead, combining calibrated OES feedback with automated spot adjustment could enable adaptive stoichiometry control during growth. This approach may be particularly useful for composition-sensitive thin film materials and devices, where small stoichiometric deviations can strongly affect their properties and performance. Extending this strategy to other material systems could provide a practical route toward precise and reproducible thin-film synthesis.

# 4. Experimental Section

*Substrate Preparation*: $SrCuO_2$ thin films were grown on $SrTiO_3(001)$ substrates commercially obtained from SHINKOSHA Co., Ltd. (Yokohama, Japan) as 15 × 15 × 0.5 mm one-side-polished STEP-grade wafers. The wafers were diced into $5 \times 5$ $mm^2$ pieces prior to use. Before loading into the deposition chamber, substrates were sonicated sequentially in acetone and isopropyl alcohol for 5 min each and blown dry with $N_2$. The substrates were then bonded to the sample holder using silver paste and baked on a hot plate at 150 °C for 15 min prior to loading.

*Thin Film Depositions*: $SrCuO_2$ thin films were deposited by pulsed laser deposition (PLD) using a KrF excimer laser ($\lambda$ = 248 nm, pulse width ~25 ns, COMPex 205F, Coherent). The base pressure of the deposition chamber was maintained below $9 \times 10^{-8}$ Torr prior to deposition. A single nominally stoichiometric $SrCuO_2$ ceramic target (Sr:Cu = 1:1) was used for all depositions. Details of the X-ray diffraction (XRD) characterization are provided in Section S5 (Supporting Information). The target was rotated continuously during deposition to ensure uniform ablation and prevent preferential cratering. Prior to each deposition, the target surface was pre-ablated with 30,000 pulses to remove surface contaminants and expose a fresh ablation surface. The target-to-substrate distance was fixed at 5 cm for all depositions. The substrate temperature was maintained at 530 °C, and the oxygen partial pressure was held at 50 mTorr during growth. The laser repetition rate and pulse energy were fixed at 3 Hz and 300 mJ, respectively. The laser spot geometry was varied by adjusting the lens position, giving either a focus mode (elongated elliptical spot; $(2.7–3.6) \times 10^{-2}$ $cm^2$) or an image mode (projected square spot; $(5.3–21.3) \times 10^{-2}$ $cm^2$). The laser pulse energy was kept constant while the spot geometry was varied, so the average fluence at the target ranged from about 1.4 to 11.2 J $cm^{-2}$. All films were deposited with a fixed number of 900 pulses (3 Hz, 5 min). After deposition, the films were cooled to room temperature at a rate of 50 °C/min under the same oxygen partial pressure used during growth. Film thicknesses were determined by fitting XRD thickness fringes using MATLAB and independently estimated from the Kiessig fringe spacing in X-ray reflectivity (XRR) measurements.

*In-Situ Optical Emission Spectroscopy*: Plasma plume emission during PLD was monitored in real time using an Ocean Insight HR4PRO spectrometer with a wavelength range of 200–1100 nm. The optical resolution, defined as the full width at half maximum (FWHM), was approximately 0.1 nm. An optical fiber was fixed at a constant collection angle and distance from the chamber viewport across all deposition conditions to ensure consistent signal collection geometry. The integration time was adjusted for each deposition condition to avoid detector saturation while maintaining signal linearity; since only the integrated intensity ratio $f_{\mathrm{Sr}}/f_{\mathrm{Cu}}$ was used for analysis, absolute intensity variations due to differing integration times do not affect the results. The peaks observed at 496.6 and 522.3 nm were assigned to Sr I and Cu I, respectively, by comparison with the NIST Atomic Spectra Database [44]. Emission peaks were fitted with Voigt functions, and the integrated peak areas were used to calculate the Sr/Cu emission intensity ratio for each spot geometry. The OES signal reflects the relative population and excitation state of each species in the plasma plume and is used here as a kinetic indicator of cation-flux balance rather than a direct measurement of film composition. Raw spectra for all spot geometries are shown in Section S1 (Supporting Information).

*X-Ray Diffraction*: Structural characterization of the $SrCuO_2$ films was performed by high-resolution X-ray diffraction (HRXRD) using a Rigaku SmartLab SE diffractometer with Cu $K\alpha_1$ radiation ($\lambda$ = 1.5406 Å). Out-of-plane $2\theta–\omega$ scans were performed along the (00l) reflections to confirm phase formation, determine the crystallographic orientation, and extract the out-of-plane $c$-axis lattice parameter. The (002) and (001) diffraction peaks were individually fitted by profile fitting to obtain integrated intensities. The (002)/(001) integrated intensity ratio was used as a structural indicator of relative Sr occupancy, following the approach of Norton *et al.* [6], who demonstrated that this ratio is sensitive to Sr content in the infinite-layer unit cell through the structure-factor dependence of (00l) reflections on A-site occupancy. XRD patterns of infinite-layer $SrCuO_2$ (space group $P4/mmm$) were simulated using VESTA (version 3.90.6a) with lattice parameters of $a$ = 3.93 Å and $c$ = 3.43 Å. The Sr occupancy was systematically varied to calculate the corresponding $I$ (002)/$I$ (001) ratios (Figure 3e).

*Scanning Transmission Electron Microscopy*: Cross-sectional TEM specimens were prepared using a Helios 5 UX focused ion beam (FIB) system with carbon/platinum protective layers deposited prior to milling. STEM imaging and spectroscopy were performed at the Core Research Facilities, Pusan National University, on a JEOL JEM-ARM200F operated at 200 kV. The microscope was equipped with a CEOS probe aberration corrector and a Gatan GIF Continuum ER spectrometer. High-angle annular dark-field (HAADF)-STEM imaging was used to examine the film–substrate interface and local crystal structure. Image pixel sizes were calibrated against the measured $SrTiO_3$ substrate lattice ($a$ = 3.905 Å) with XRD. EELS spectra were acquired in Dual EELS mode at a camera length of 2 cm with a 5 mm spectrometer entrance aperture. The dispersion was 0.15 eV per channel, and each spectrum was recorded as 50 frames with an exposure of 0.5 s each. Each high-loss spectrum was aligned to its simultaneously acquired zero-loss peak. The nominal energy resolution, measured as the FWHM of the zero-loss peak, was ~0.6 eV. O K-edge and Cu $L_{2,3}$-edge spectra were acquired to investigate changes in Cu–O hybridization and hole-related electronic states, and Sr $L_{2,3}$-edge spectra were also acquired (Section S6, Supporting Information). A power-law background subtraction was applied to the EELS spectra, which were then normalized using a consistent procedure for comparison across samples. STEM–EELS analyses were performed on three representative films grown with laser spot areas of $2.7 \times 10^{-2}$ $cm^2$ (focus mode), $5.3 \times 10^{-2}$ $cm^2$ (image mode), and $15.3 \times 10^{-2}$ $cm^2$ (image mode), selected to represent distinct Sr/Cu emission responses observed by OES.

*X-Ray Absorption Spectroscopy*: Cu $L_{2,3}$-edge X-ray absorption spectroscopy (XAS) measurements were performed at the Pohang Accelerator Laboratory (PAL), Korea, in total electron yield (TEY) mode at 300 K. The photon-energy scale was calibrated using a separately measured Cu reference, and the TEY signal was normalized to the incident photon intensity ($I_0$). The corresponding spectra are presented in Section S3 (Supporting Information).

*Resistivity Measurements*: Temperature-dependent electrical resistivity was measured in a four-probe configuration over the range of 15–300 K using a Lake Shore Model 331 temperature controller. Au electrodes were deposited onto the $SrCuO_2$ films through a shadow mask. A constant direct current of 0.1 μA was applied using a Keithley 2401 SourceMeter, and the longitudinal voltage ($V_{xx}$) was measured using a Keithley 2182A nanovoltmeter. Electrical resistivity was calculated from the measured resistance using the film thickness and electrode geometry (Section S7, Supporting Information).

*Plume Transport Simulation*: The Sr/Cu arrival ratio at the substrate was calculated using a collision-mediated plume transport model based on the framework of Packwood *et al.* [34]. The model incorporates fluence-dependent initial plume dispersion and species-dependent collisions with the background gas. We used a phenomenological lateral spreading parameter of $\alpha_{Sr} = 14$ for Sr. The sensitivity of the modeled Sr/Cu arrival ratio to $\alpha_{Sr}$ is summarized in Table S1 (Supporting Information). The model uses the experimental target-to-substrate distance (5 cm), $O_2$ pressure (50 mTorr), and $5 \times 5$ $mm^2$ substrate collection area. The calculated Sr/Cu arrival ratio was normalized to the reference spot geometry ($L_x = L_y = 1.15$ mm). Detailed mathematical formulations are provided in Section S4 (Supporting Information).

*Statistical Analysis*: OES spectra were processed using asymmetric least-squares baseline subtraction and Voigt peak fitting. The Sr/Cu emission ratios were calculated from the integrated peak intensities of the Sr I and Cu I emission lines. For each laser spot condition, OES measurements were performed in at least ten independent deposition runs. The mean and SD of the Sr/Cu emission ratios were calculated using Microsoft Excel. The data in Figure 2e are presented as mean ± SD. No statistical hypothesis testing was performed.

# Acknowledgements

This work was supported by the Korea Basic Science Institute (National Research Facilities and Equipment Center) grant funded by the Ministry of Science and ICT (No. RS-2024-00404737) and the National Research Foundation of Korea (NRF) grant funded by the Korea government (MSIT) (No. RS-2025-00558200, No. RS-2026-25498311 and No. RS-2026-25508298). ChatGPT (GPT-6.2, OpenAI) and Claude (Opus 5.5, Anthropic) were used during manuscript preparation to improve English grammar and clarity.

# Conflict of Interest

The authors declare no conflict of interest.

# Author Contributions

W.J.K. conceived and designed the experiments. J.L., J.W.L., and H.L. grew and characterized the samples. J.L. and S.L. performed the optical emission spectroscopy measurements and analysis under the supervision of O.L.L. H.L. performed the resistivity measurements and M.L. contributed to figure preparation. Y.M. performed the X-ray absorption spectroscopy measurements under the supervision of H.J. K.K. performed the transmission electron microscopy measurements and analysis. J.L., K.K., and W.J.K. wrote the manuscript with input from all authors.

# Data Availability Statement

The data presented in the figures and other findings of this study are available from the corresponding authors upon reasonable request.

# Laser Spot Geometry Engineering for In-Situ Stoichiometry Tuning in Pulsed Laser Deposition

Jaewoo Lee[1,2], Jiwon Lee[1,2], Hyungmok Lee[1,2], Sungho Lee[1,2], Yeongdeuk Mun[3], Minjoon Lee[1,2], Hyoungjeen Jeen[3], Oi Lun Li[1,2], Kunmo Koo[1,2*] and Woo Jin Kim[1,2*]

[1] *School of Materials Science and Engineering, Pusan National University, 2, Busandaehak-ro-63-beon-gil, Busan, Geumjeong-gu, 46241 Republic of Korea*

[2] *Institute of Materials Technology, Pusan National University, 2, Busandaehak-ro-63-beon-gil, Busan, Geumjeong-gu, 46241 Republic of Korea*

[3] *Department of Physics, Pusan National University, 2, Busandaehak-ro-63-beon-gil, Busan, Geumjeong-gu, 46241 Republic of Korea*

[*]Correspondence to: (kunmo.koo@pusan.ac.kr, woojin@pusan.ac.kr)

# Supporting Information

## Section S1. Raw optical emission spectra of the pulsed laser deposition (PLD) plasma plume under different laser spot geometries

Optical emission spectra were recorded in-situ during $SrCuO_2$ thin-film growth using an Ocean Insight HR4PRO spectrometer (spectral range: 200–1100 nm; optical resolution: approximately 0.1 nm full width at half maximum). A fixed collection angle and fiber position relative to the chamber viewport ensured consistent collection geometry across all deposition conditions. The integration time was adjusted for each laser spot condition to avoid detector saturation while maintaining a linear detector response.

Figures S1.1 and S1.2 present the raw spectra over the 400–800 nm wavelength range for four focus mode and three image mode spot conditions, respectively. The raw spectra are shown without background subtraction, peak fitting, or intensity normalization. The red and blue markers indicate Sr I and Cu I emission features, respectively, identified with reference to the National Institute of Standards and Technology (NIST) Atomic Spectra Database [1]. Because the integration time varied between measurement conditions, the absolute intensities of the raw spectra cannot be directly compared across different spot conditions.

For the quantitative analysis in Figure 2e, the local background was removed using the asymmetric least-squares (ALS) method, followed by Voigt fitting of the selected emission peaks. The integrated Sr I and Cu I peak intensities, $f_{\mathrm{Sr}}$ and $f_{\mathrm{Cu}}$, were used to calculate the relative emission ratio, $f_{\mathrm{Sr}}/f_{\mathrm{Cu}}$. Because both signals were obtained from the same spectrum, the common intensity scaling associated with integration time cancels in their ratio, provided that the detector response remains linear. This ratio serves as a relative indicator of Sr- and Cu-related emission in the plume rather than a direct measurement of film composition, because optical emission also depends on the excited-state populations and plasma excitation conditions [2].

## Focus mode

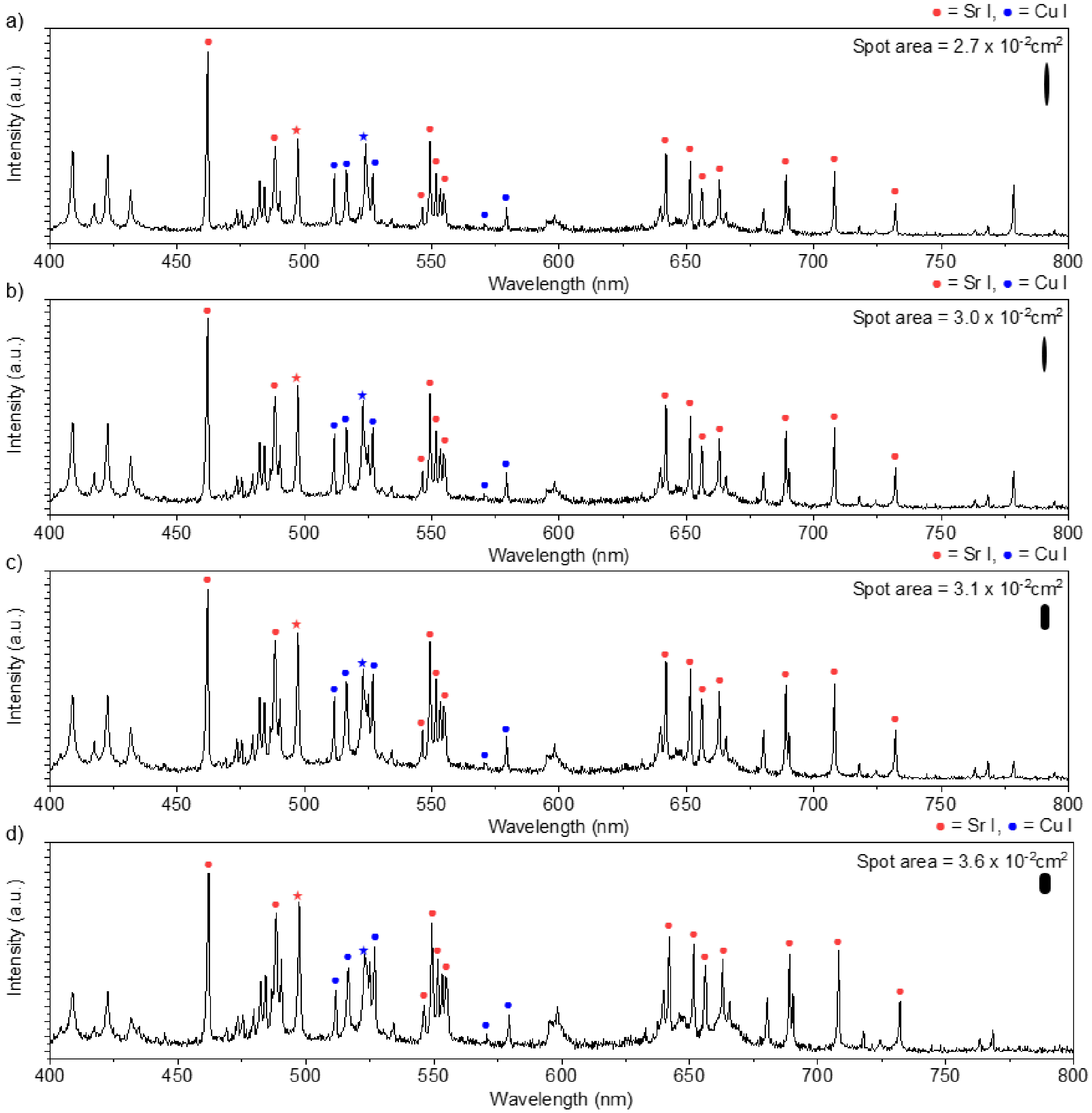

**Figure S1.1. Raw optical emission spectra of the PLD plasma plume recorded in focus mode at laser spot areas of a) 2.7, b) 3.0, c) 3.1, d) 3.6 $\times$ $10^{-2}$ $cm^2$.** Red and blue markers indicate Sr I and Cu I emission features, respectively.

The black symbols at the upper right of each spectrum indicate the corresponding laser spot geometry. The spectra are shown without background subtraction or intensity normalization.

# Image mode

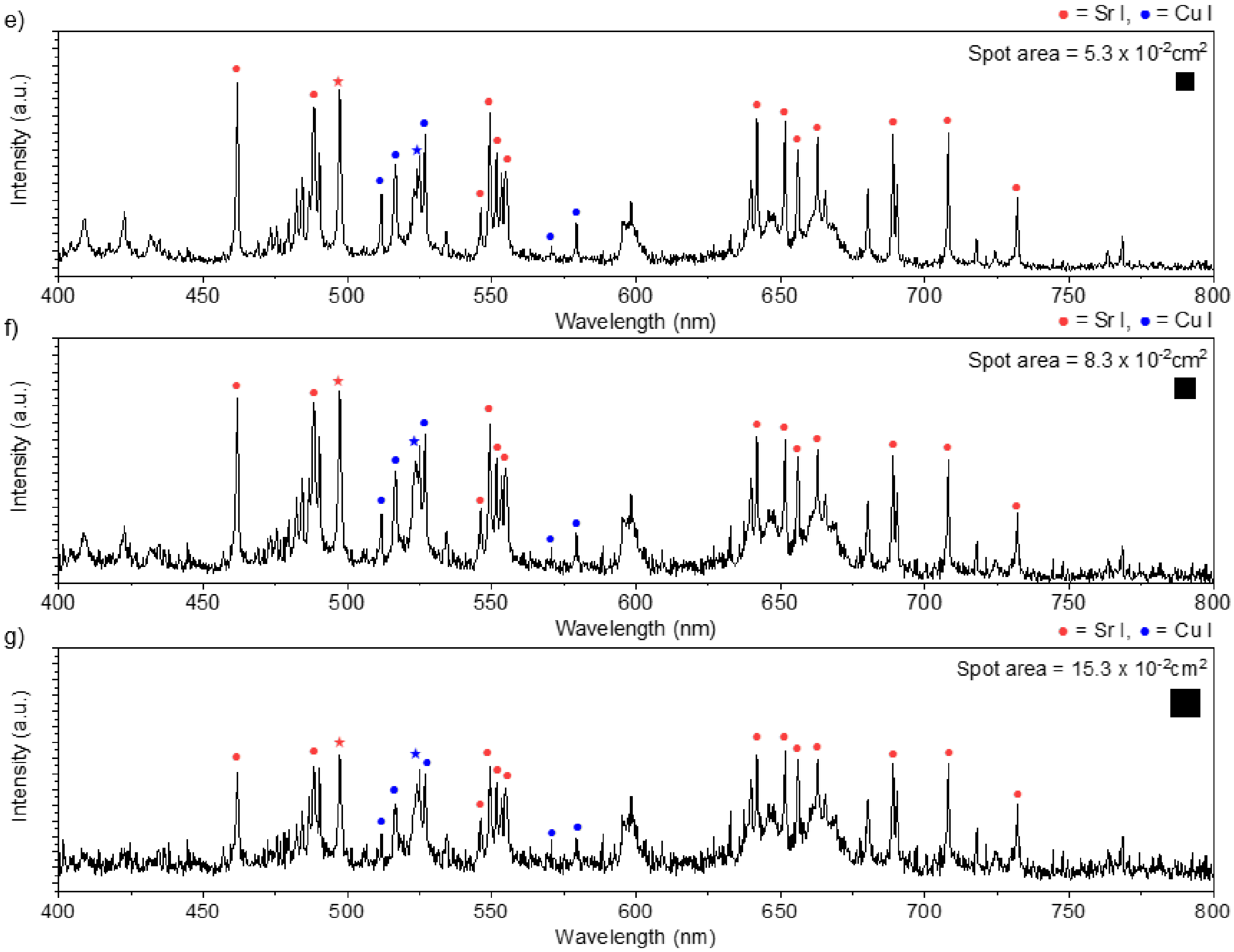

**Figure S1.2. Raw optical emission spectra of the PLD plasma plume recorded in image mode at laser spot areas of e) 5.3, f) 8.3, g) 15.3 $\times$ $10^{-2}$ $cm^2$**. The color scheme and data presentation are identical to those in Figure S1.1.

# Section S2. Transmission electron microscopy (TEM) data

## Local *c*-axis lattice parameter profile across the $SrCuO_2$/$SrTiO_3$ interface

High-angle annular dark-field scanning transmission electron microscopy (HAADF-STEM) intensity profiles were extracted along the growth direction across the $SrCuO_2$/$SrTiO_3$ interfaces for three growth conditions: a) focus mode (Sr-deficient), b) image mode (nearly stoichiometric), and c) image mode (Sr-deficient) (Figure S2.1). Successive intensity maxima were located, and their peak-to-peak separations were converted into local out-of-plane lattice spacings using the calibrated images [3]. For each image, the measured lattice spacings were calibrated using the average $SrTiO_3$ substrate spacing as an internal reference (3.905 Å), and the same calibration factor was applied to all measured spacings. The resulting average local *c*-axis spacings were 3.50, 3.49, and 3.52 Å for conditions (a), (b), and (c), respectively. The small deviations from the X-ray diffraction (XRD)-derived lattice parameters may result from STEM image calibration errors.

Previous studies of infinite-layer $Sr_{1-x}CuO_{2-\delta}$ films reported changes in the *c*-axis lattice parameter associated with Sr deficiency [4]. The nearly stoichiometric film showed the smallest average spacing, while the two Sr-deficient films exhibited larger values, qualitatively consistent with the XRD trends. Local lattice spacings may also vary across the film-substrate interface. Thus, these profiles are used to assess local structural periodicity and spacing variations, rather than to quantify the Sr-vacancy concentration.

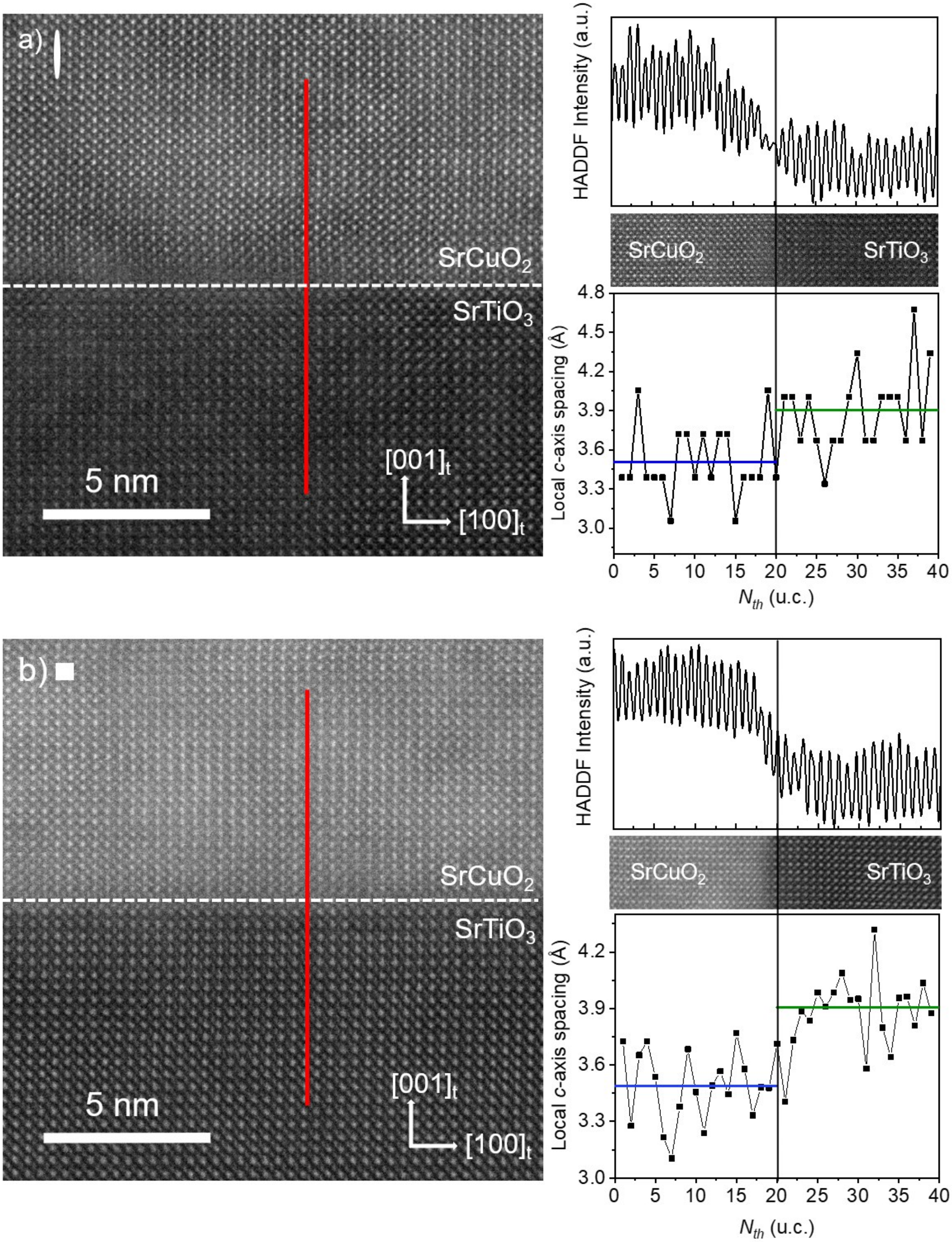

a)
$SrCuO_2$
$SrTiO_3$
5 nm
$[001]_t$
$[100]_t$
HADDF Intensity (a.u.)
$SrCuO_2$
$SrTiO_3$
Local *c*-axis spacing (Å)
4.8
4.5
4.2
3.9
3.6
3.3
3.0
0 5 10 15 20 25 30 35 40
$N_{th}$ (u.c.)
b)
$SrCuO_2$
$SrTiO_3$
5 nm
$[001]_t$
$[100]_t$
HADDF Intensity (a.u.)
$SrCuO_2$
$SrTiO_3$
Local *c*-axis spacing (Å)
4.2
3.9
3.6
3.3
3.0
0 5 10 15 20 25 30 35 40
$N_{th}$ (u.c.)

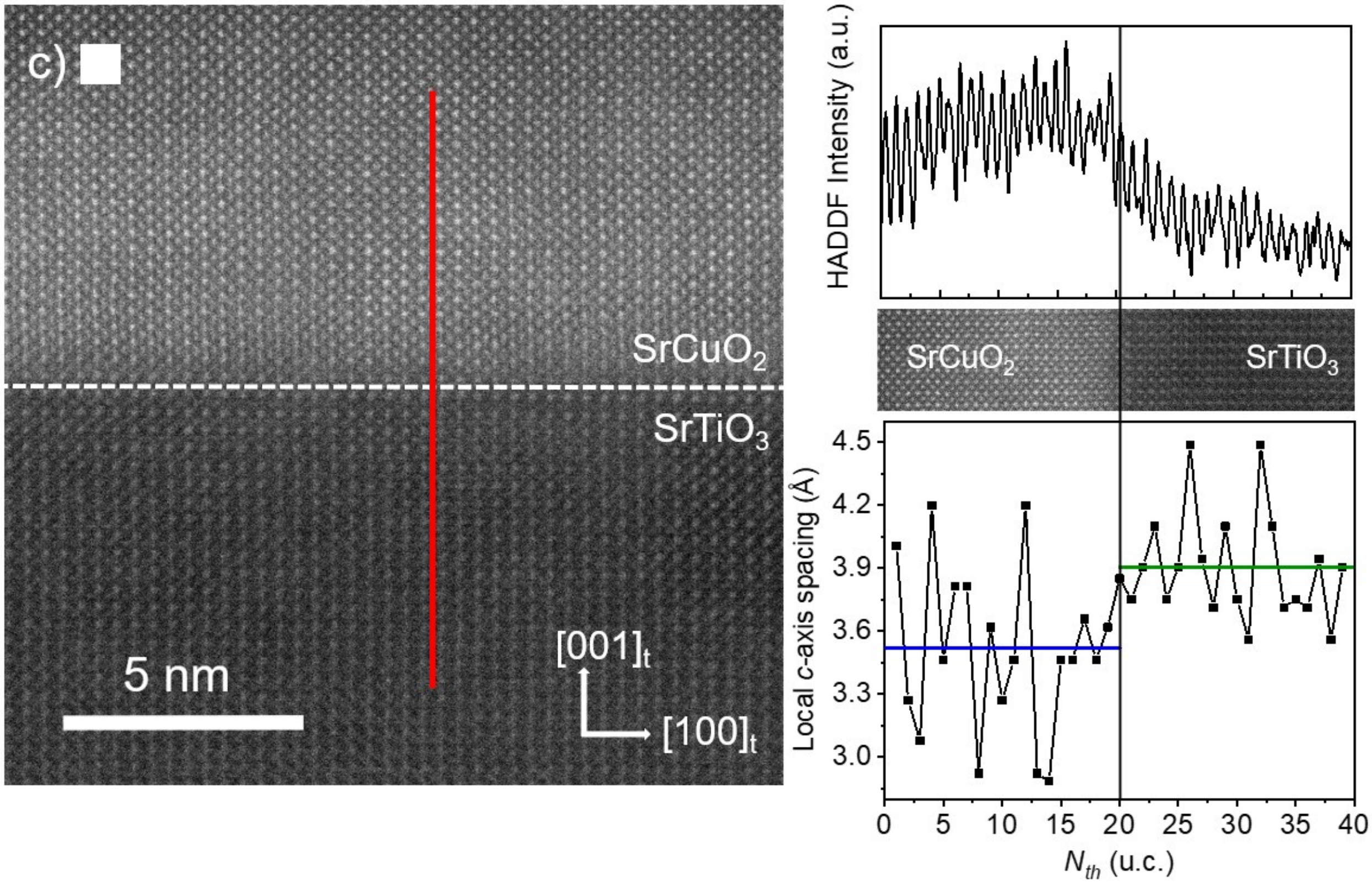

**Figure S2.1. Local out-of-plane lattice-spacing analysis across the $SrCuO_2$/$SrTiO_3$ interface.** a) Cross-sectional HAADF-STEM image, corresponding intensity profile, and local lattice-spacing plot of the Sr-deficient $SrCuO_2$ film grown in focus mode. b) Corresponding analysis of the nearly stoichiometric film grown in image mode. c) Corresponding analysis of the Sr-deficient film grown in image mode. The red vertical lines indicate the line scan paths used to extract HAADF-STEM intensity, while the white dashed lines mark the film-substrate interfaces. The blue and green horizontal lines indicate the average local c-axis spacings of $SrCuO_2$ and $SrTiO_3$, respectively. The white symbols indicate the corresponding laser spot geometries. Scale bars: 5 nm.

## Low-magnification cross-sectional TEM images of $SrCuO_2$ thin films

Low-magnification cross-sectional TEM images of the three representative $SrCuO_2$ films are arranged in the same order as the HAADF-STEM analysis in Figure 4a–c and Figure S2.1. The images show continuous $SrCuO_2$ layers and uniform film-substrate interfaces over wider observed regions (Figure S2.2), complementing the atomic-resolution STEM analysis.

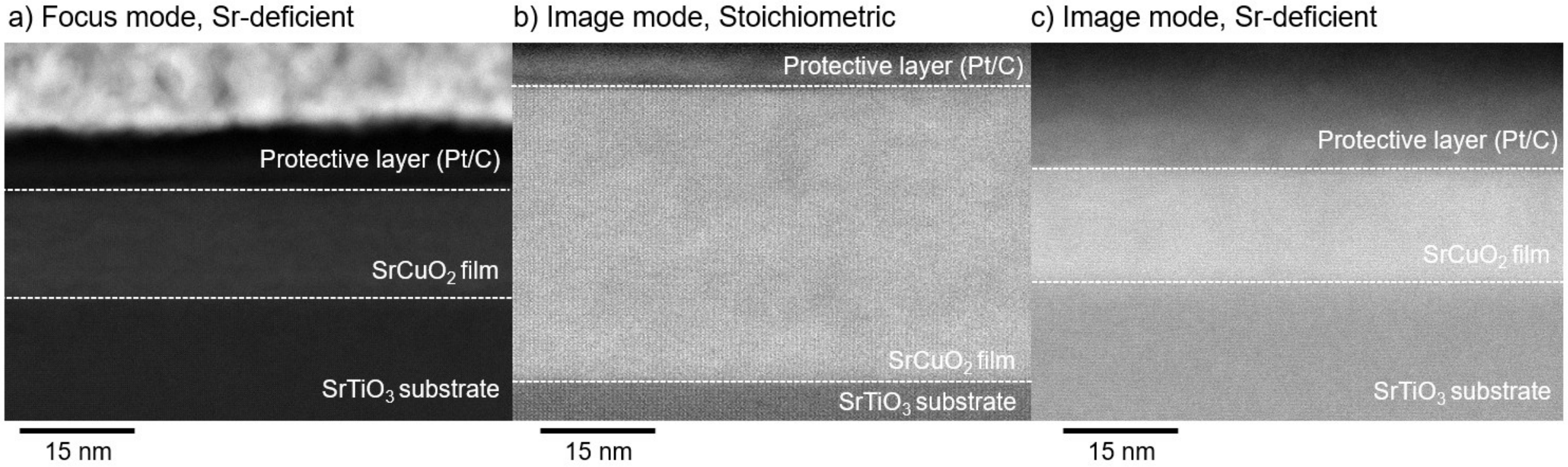

**Figure S2.2. Low-magnification cross-sectional TEM images of $SrCuO_2$ films grown under three deposition conditions**. a) Sr-deficient film deposited in focus mode, b) Nearly stoichiometric film deposited in image mode, c) Sr-deficient film deposited in image mode. All three films exhibit continuous $SrCuO_2$ layers and relatively uniform film-substrate interfaces over the examined regions. White dashed lines indicate the approximate boundaries of the $SrCuO_2$ layers. Scale bars: 15 nm.

# Section S3. Cu $L_{2,3}$-edge X-ray absorption spectroscopy

Cu $L_{2,3}$-edge X-ray absorption spectroscopy (XAS) was used to compare three representative $SrCuO_2$ films: a Sr-deficient focus mode film, a nearly stoichiometric image mode film, and a Sr-deficient image mode film, grown with laser spot areas of $2.7 \times 10^{-2}$, $5.3 \times 10^{-2}$, and $15.3 \times 10^{-2}$ $cm^2$, respectively (Figure S3). The spectra show Cu $L_3$ and $L_2$ peaks near 930.7 and 950.6 eV, respectively. Their main peaks largely overlap, indicating that the dominant Cu-related absorption features remain similar across the samples.

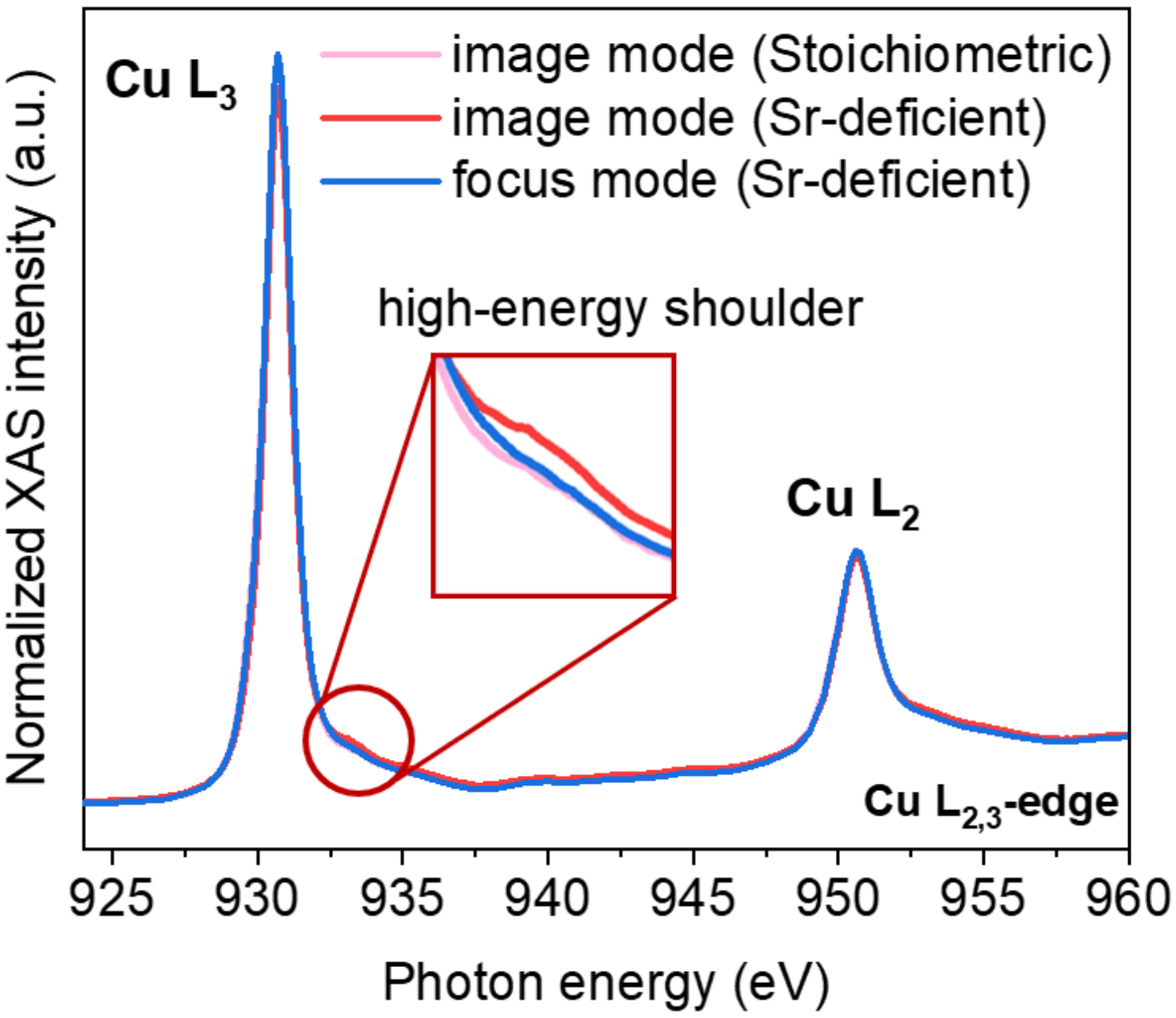

**Figure S3. Cu $L_{2,3}$-edge X-ray absorption spectroscopy (XAS) spectra of $SrCuO_2$ thin films grown under three conditions: Sr-deficient focus mode ($2.7 \times 10^{-2}$ $cm^2$; blue), nearly stoichiometric image mode ($5.3 \times 10^{-2}$ $cm^2$; pink), and Sr-deficient image mode ($15.3 \times 10^{-2}$ $cm^2$; red)**. The spectra were acquired in total electron yield (TEY) mode at 300 K, and the TEY signal was normalized to the incident photon intensity ($I_0$). The spectra were further normalized to the pre-edge baseline for comparison. The spectra show a Cu $L_3$ main peak near 930.7 eV, a weak high-energy shoulder around 932.8 eV, and a Cu $L_2$ peak near 950.6 eV. The inset magnifies the high-energy side of the Cu $L_3$ edge to highlight the subtle line shape differences among the samples.

A weak shoulder peak is observed on the high-energy side of the Cu $L_3$ main peak, with the most pronounced contribution in the Sr-deficient image mode film. This trend is consistent with the enhanced shoulder-region spectral weight observed in the Cu $L_{2,3}$-edge electron energy-loss spectroscopy (EELS) spectra of the Sr-deficient film relative to the nearly stoichiometric reference (Figure 4e). This spectral feature suggests a modification of Cu–O hybridized unoccupied states involving ligand-hole-related contributions [5,6]. The XAS results therefore provide complementary qualitative evidence for the electronic-structure changes associated with Sr deficiency.

# Section S4. Collision-mediated plume transport model

## Plume distribution function

The spatial probability distribution of each ablated species p at time $t$ is expressed in a separable form as:

$$f_{\mathrm{p}}(r_x, r_y, r_z;\ t) = g_{\mathrm{p},x}(r_x;\ t)\, g_{\mathrm{p},y}(r_y;\ t)\, h_{\mathrm{p}}(r_z;\ t) \tag{S1}$$

where $g_{\mathrm{p},x}$ and $g_{\mathrm{p},y}$ describe the in-plane lateral distributions along the $x$- and $y$-directions, respectively, and $h_{\mathrm{p}}$ denotes the out-of-plane distribution along the substrate-normal direction. The lateral distribution along the $x$-direction is given by:

$$g_{\mathrm{p},x}(r_{\mathrm{x}};\ t) = \frac{1}{2L_x}[\phi(\frac{r_x + L_x}{\Omega_t}) - \phi(\frac{r_x - L_x}{\Omega_t})] \tag{S2}$$

where $L_x$ is the half-length of the laser spot along $x$, $\phi(x) = \frac{1}{\sqrt{2\pi}} \int_{-\infty}^{x} exp(-z^2/2)\, dz$ is the standard normal cumulative distribution function, and $\Omega_t$ is the time-dependent spreading term defined by Equation (S4). The out-of-plane distribution takes a Gaussian form:

$$h_{\mathrm{p}}(r_z;\ t) = \frac{1}{\sqrt{2\pi}\Omega_t} \exp(-\frac{{r_z}^2}{2{\Omega_t}^2}) \tag{S3}$$

This separable form allows the lateral and out-of-plane spreading to be treated independently, with both governed by the common spreading term $\Omega_t$.

## Time-dependent spreading term

The variance $\Omega_t^2$, which governs how broadly the plume has spread at time $t$, is given by:

$$
\begin{aligned}
\Omega_{\mathrm{t}}{}^2 = {} & \frac{2(\sigma_0{}^2 + \frac{b^2 \sigma_{\mathrm{w}}{}^2}{1 - c^2})}{\lambda(c - c^2)} [\frac{1 - e^{-\lambda t(1-c)}}{\lambda(1 - c)} - \frac{1 - e^{-\lambda t(1-c^2)}}{\lambda(1 - c^2)}] \\
& + \frac{2b^2 \sigma_{\mathrm{w}}{}^2}{\lambda(1 - c)(1 - c^2)} [t - \frac{1 - e^{-\lambda t(1-c)}}{\lambda(1 - c)}]
\end{aligned}
\tag{S4}
$$

where the parameters are defined as follows. The mass-ratio coefficients are $c = (m_{\mathrm{p}} - m_{\mathrm{q}})/(m_{\mathrm{p}} + m_{\mathrm{q}})$ and $b = 2m_{\mathrm{q}}/(m_{\mathrm{p}} + m_{\mathrm{q}})$, with $m_p$ and $m_q$ denoting the masses of the ablated species and the background gas molecule, respectively. The initial velocity dispersion $\sigma_0$, defined as the standard deviation of the initial velocity distribution of ablated species, is set to a reference value of $10^2$ m/s, representative of ablated atoms, with its fluence dependence described by Equation (S7). The thermal velocity variance of the background gas is $\sigma_w^2 = 3k_{\mathrm{B}}T/m_{\mathrm{q}}$. The hard-sphere collision frequency $\lambda$ is estimated from:

$$
\lambda = \pi(r_{\mathrm{p}} + r_{\mathrm{q}})^2 P_{\mathrm{q}} \sqrt{\frac{8}{\pi \mu k_{\mathrm{B}} T}} \tag{S5}
$$

where $r_{\mathrm{p}}$ and $r_{\mathrm{q}}$ are the hard-sphere radii of the ablated species and background gas molecule, $P_{\mathrm{q}}$ is the background gas pressure, $\mu = m_{\mathrm{p}} m_{\mathrm{q}}/(m_{\mathrm{p}} + m_{\mathrm{q}})$ is the reduced mass, $k_{\mathrm{B}}$ is the Boltzmann constant, and $T$ is the temperature. Because Sr and Cu have different masses and atomic radii, their respective values of $c$, $b$, $\mu$, and $\lambda$ differ, causing the two species to spread at different rates even under identical deposition conditions [7].

## Fluence-dependent initial dispersion

The incident fluence on the target is defined as:

$$F = \frac{E_{\text{pulse}}}{A_{\text{spot}}} \tag{S6}$$

where $E_{\text{pulse}}$ is the laser pulse energy and $A_{\text{spot}}$ is the illuminated area on the target. Here, $L_x$ and $L_y$ denote the half-lengths of the spot along the x- and y-directions, respectively. Accordingly, $A_{\text{spot}} = 4L_xL_y$ for the square image mode spot and $A_{\text{spot}} = \pi L_xL_y$ for the elliptical focus mode spot. The fluence is linked to the species-dependent initial velocity dispersion through a linear relation:

$$\sigma_0(F) = \sigma_{0,\text{ref}}(\frac{F}{F_{\text{ref}}}) \tag{S7}$$

where $\sigma_{0,\text{ref}}$ is the reference dispersion at the reference fluence $F_{\text{ref}}$. The reference fluence corresponds to the image mode spot with $L_x = L_y = 1.15$ mm at a laser pulse energy of 300 mJ. The same linear dependence on fluence is assumed for both Sr and Cu in the focus and image modes. This formulation allows spot-geometry variation to modify the initial plume dispersion through changes in fluence.

## Species-selective Sr lateral distribution correction

To account for species-dependent effective lateral spreading beyond the mass- and collision-radius-dependent terms already included in the transport model, an $\alpha$-modified in-plane distribution was introduced for Sr:

$$g_{\alpha,\mathrm{p}}(r_x;\ t) = \frac{1}{2L_x}\left[\phi\left(\frac{\alpha_{\mathrm{p}}(r_x + L_x)}{\Omega_t}\right) - \phi\left(\frac{\alpha_{\mathrm{p}}(r_x - L_x)}{\Omega_t}\right)\right] \tag{S8}$$

Here, $\alpha_{\mathrm{p}}$ is a dimensionless parameter describing the effective lateral spreading of species p. The effective lateral width scales as $\Omega_t/\alpha_{\mathrm{p}}$, such that a larger $\alpha_{\mathrm{p}}$ corresponds to a narrower lateral distribution. Equation (S8) gives the $\alpha$-scaled distribution for a rectangular source; an analogous expression applies along the $y$-direction. For the focus mode, the elliptical spot area is used in the fluence calculation, while the same separable in-plane distribution is retained. We use Cu as the reference species ($\alpha_{\mathrm{Cu}} = 1$, Equation (S2)), and set $\alpha_{\mathrm{Sr}} = 14$ as a phenomenological reference value. Across the tested $\alpha_{\mathrm{Sr}}$ values, increasing spot area consistently increased the modeled Sr/Cu arrival ratio in focus mode and decreased it in image mode, although the magnitude of each change depended on $\alpha_{\mathrm{Sr}}$ (Table S1). These values were not independently determined from measured species-resolved angular distributions or derived from atomic masses.

Species-dependent angular distributions and mass-dependent compositional deviations during PLD have been reported experimentally [8,9], while numerical plume modeling has also employed an empirically specified initial plume shape [10]. These studies motivate allowing species-dependent lateral spreading, but do not independently determine the numerical value of $\alpha_{\mathrm{Sr}}$ used here.

Importantly, the effects of the Sr and Cu atomic masses and effective hard-sphere radii are already incorporated through $c$, $b$, $\mu$ and $\lambda$ in Equations (S4) and (S5). The $\alpha$ correction should therefore be interpreted as an additional phenomenological description of the effective plume distribution, rather than as a second mass-ratio correction.

## Normalized Sr/Cu arrival ratio

The modeled Sr/Cu arrival ratio was defined from the time-integrated distributions at the substrate:

$$\rho(L_x, L_y) = \frac{\int_0^{\infty} [\int_{-L_{Sx}}^{L_{Sx}} g_{\alpha,\mathrm{Sr}}(x;\, t)\, dx][\int_{-L_{Sy}}^{L_{Sy}} g_{\alpha,\mathrm{Sr}}(y;\, t)\, dy] h_{\mathrm{Sr}}(H, t) dt}{\int_0^{\infty} [\int_{-L_{Sx}}^{L_{Sx}} g_{\alpha,\mathrm{Cu}}(x;\, t)\, dx][\int_{-L_{Sy}}^{L_{Sy}} g_{\alpha,\mathrm{Cu}}(y;\, t)\, dy] h_{\mathrm{Cu}}(H, t)\, dt} \qquad \text{(S9)}$$

Here, $g_{\alpha,\mathrm{p}}(x;\, t)$ and $g_{\alpha,\mathrm{p}}(y;\, t)$ represent the $\alpha$-corrected lateral distributions of species $\mathrm{p}$ (Sr or Cu) evaluated using $L_x$ and $L_y$, respectively, as defined in Equation (S8). The integrals over $x$ and $y$ run over the substrate collection area $[-L_{Sx}, L_{Sx}] \times [-L_{Sy}, L_{Sy}]$, and $H$ is the target-to-substrate distance (5 cm). The collection half-widths are fixed at $L_{Sx} = L_{Sy} = 2.5$ mm, corresponding to a $5 \times 5$ $mm^2$ substrate area for all spot conditions. The time integrals in Equation (S9) were evaluated numerically up to 50 ms. To focus on the relative compositional shift caused by changes in spot geometry, the calculated $\rho$ values were normalized to a reference condition:

$$\rho^{\mathrm{norm}}(L_x, L_y) = \frac{\rho(L_x, L_y)}{\rho^{\mathrm{ref}}}, \quad \rho^{\mathrm{ref}} = \rho(1.15\ \mathrm{mm}, 1.15\ \mathrm{mm}) \qquad \text{(S10)}$$

The reference condition ($L_x = L_y = 1.15$ mm) corresponds to the $5.3 \times 10^{-2}$ $cm^2$ image mode spot. This normalization allows the relative changes in the modeled Sr/Cu arrival ratio to be compared across different spot geometries using a common reference condition. The resulting $\rho^{\mathrm{norm}}(L_x, L_y)$ map should therefore be interpreted as showing relative changes in the Sr/Cu arrival ratio induced by laser spot geometry, rather than as a direct quantitative prediction of film composition.

## Sensitivity analysis of the lateral spreading parameter $\alpha_{\mathrm{Sr}}$

To assess the sensitivity of the simulated Sr/Cu arrival ratio to the phenomenological lateral-spreading parameter, $\alpha_{\mathrm{Sr}}$ was varied over 1, 2, 4, 8, 12, 14, and 20, while $\alpha_{\mathrm{Cu}}$ was fixed at 1. For both optical modes, the calculations used the same fluence-dependent initial dispersion, spot-area convention, fixed $5 \times 5\ \mathrm{mm}^2$ substrate collection area, and numerical settings as in Figure 5. The reference setting used for Figure 5 was $\alpha_{\mathrm{Sr}} = 14$, and the parameter was kept constant across all spot conditions.

Within each optical mode, the response is expressed as the relative change between the largest-area and smallest-area experimental spot conditions:

$$\Delta(\mathrm{Sr/Cu})(\%) = 100\left[\frac{\rho_{\text{largest area}}}{\rho_{\text{smallest area}}} - 1\right] \tag{S11}$$

Here, $\rho$ denotes the modeled Sr/Cu arrival ratio defined by Equation (S9), rather than the experimentally measured optical emission spectroscopy (OES) Sr/Cu emission ratio.

| $\alpha_{\mathrm{Sr}}$ | $\alpha_{\mathrm{Cu}}$ | Focus: Δ(Sr/Cu) (%) | Image: Δ(Sr/Cu) (%) |
| --- | --- | --- | --- |
| 1 | 1 | +0.0019 | -0.0077 |
| 2 | 1 | +0.0391 | -0.1472 |
| 4 | 1 | +0.1823 | -0.6805 |
| 8 | 1 | +0.6746 | -2.4781 |
| 12 | 1 | +1.2794 | -4.6132 |
| **14** | **1** | **+1.5720** | **-5.6198** |
| 20 | 1 | +2.3047 | -8.0638 |

**Table S1. Sensitivity of the simulated Sr/Cu arrival ratio to the lateral spreading parameter $\alpha_{\mathrm{Sr}}$, with $\alpha_{\mathrm{Cu}}$ fixed at 1.**

When $\alpha_{\mathrm{Sr}} = 1$, the magnitudes of the calculated changes are below 0.01% for both modes, although their signs are opposite (Table S1). As $\alpha_{\mathrm{Sr}}$ increases, the magnitude of the changes increases, while the opposite signs are retained over the range. At the reference setting ($\alpha_{\mathrm{Sr}} = 14$), the relative changes are +1.5720% for focus mode and −5.6198% for image mode. This sensitivity analysis demonstrates how the phenomenological parameter affects the magnitude of the modeled mode-dependent variation but does not independently establish a unique value of $\alpha_{\mathrm{Sr}}$. The modeled Sr/Cu arrival ratio is not a direct quantitative prediction of either the OES emission ratio or the film composition.

## Origin of the circular $\rho^{\mathrm{norm}}$ contours

The nearly circular contours of $\rho^{\mathrm{norm}}$ in Figure 5 can be understood from the lateral distributions in Equations (S2) and (S8). In this model, the lateral distribution of each species is represented by a uniform source of half-length $L$ convolved with a Gaussian of width $\Omega_t/\alpha_{\mathrm{p}}$. This convolution adds a variance of $L^2/3$ to the Gaussian along each in-plane direction. For Sr ($\alpha_{\mathrm{Sr}} = 14$), the narrower effective lateral distribution makes the fraction collected on the substrate more sensitive to changes in $L_x$ and $L_y$. For Cu ($\alpha_{\mathrm{Cu}} = 1$), the broader lateral distribution makes the collected fraction less sensitive to these changes. To first order, $\rho^{\mathrm{norm}}$ therefore decreases as $L_x^2 + L_y^2$ increases, giving nearly circular contours, whereas a dependence on the spot area alone would give hyperbolic contours, $L_x L_y$ = constant. Because this dependence is quadratic, the longer half-length has a greater influence on the Sr/Cu arrival ratio. In the focus mode, the smallest spot area ($L_x \approx 0.40$ mm, $L_y \approx 2.12$ mm) gives $L_x^2 + L_y^2 \approx 4.7$ $\mathrm{mm}^2$, whereas the largest spot area ($L_x \approx 0.86$ mm, $L_y \approx 1.34$ mm) gives about 2.5 $\mathrm{mm}^2$. The decrease in the long half-length has a greater effect than the increase in the short half-length, leading to a higher modeled Sr/Cu arrival ratio. In contrast, both half-lengths increase in image mode, resulting in a lower Sr/Cu arrival ratio.

# Section S5. X-ray diffraction analysis of the $SrCuO_2$ ceramic target

The crystalline phase of the $SrCuO_2$ ceramic target used for PLD was examined by XRD using a Rigaku SmartLab SE diffractometer with Cu $K\alpha_1$ radiation ($\lambda$ = 1.5406 Å). Figure S5 compares the measured diffraction pattern of the target with a reference pattern of orthorhombic $SrCuO_2$. The agreement between the observed diffraction peaks and the reference pattern supports the identification of the orthorhombic $SrCuO_2$ phase in the ceramic target used for thin film growth. Although the ceramic target exhibits the orthorhombic phase, the deposited films adopt the tetragonal infinite-layer structure (Figure 3a), consistent with previous PLD studies on $SrTiO_3$ substrates [11,12].

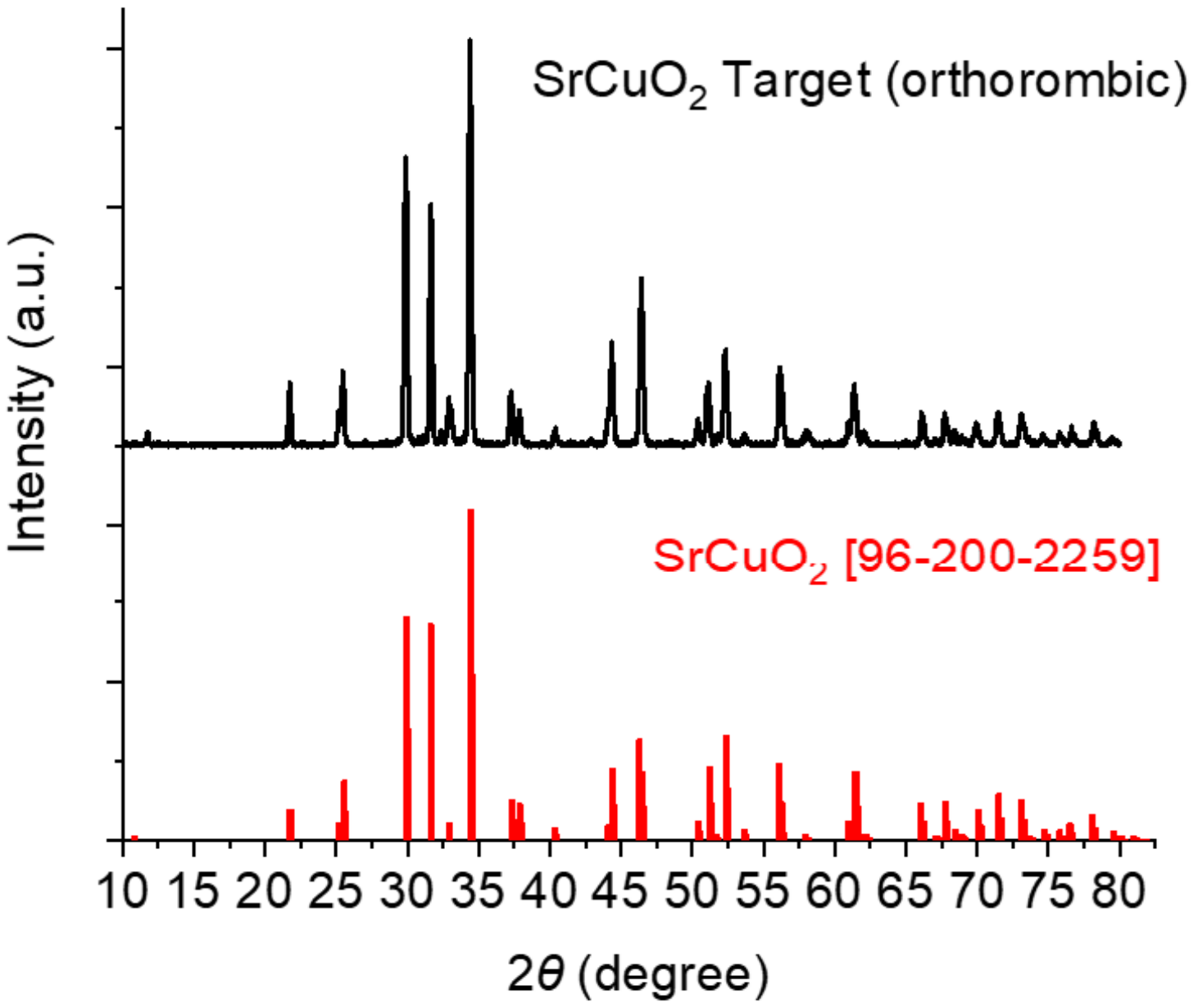

**Figure S5. XRD pattern of the $SrCuO_2$ ceramic target used for PLD, compared with the reference diffraction pattern of $SrCuO_2$.**

# Section S6. Sr $L_{2,3}$-edge EELS spectra

Figure S6 compares the Sr $L_{2,3}$-edge EELS spectra of $SrCuO_2$ thin films grown in focus mode (Sr-deficient; blue), image mode (nearly stoichiometric; pink), and image mode (Sr-deficient; red). The characteristic Sr $L_3$- and $L_2$-edge features show no clear systematic changes in peak position or overall line shape across the three films. This observation suggests that the local Sr electronic environment remains broadly similar across the three conditions. However, the relatively low signal-to-noise ratio at these high energy losses limits the detection of subtle spectral differences [13].

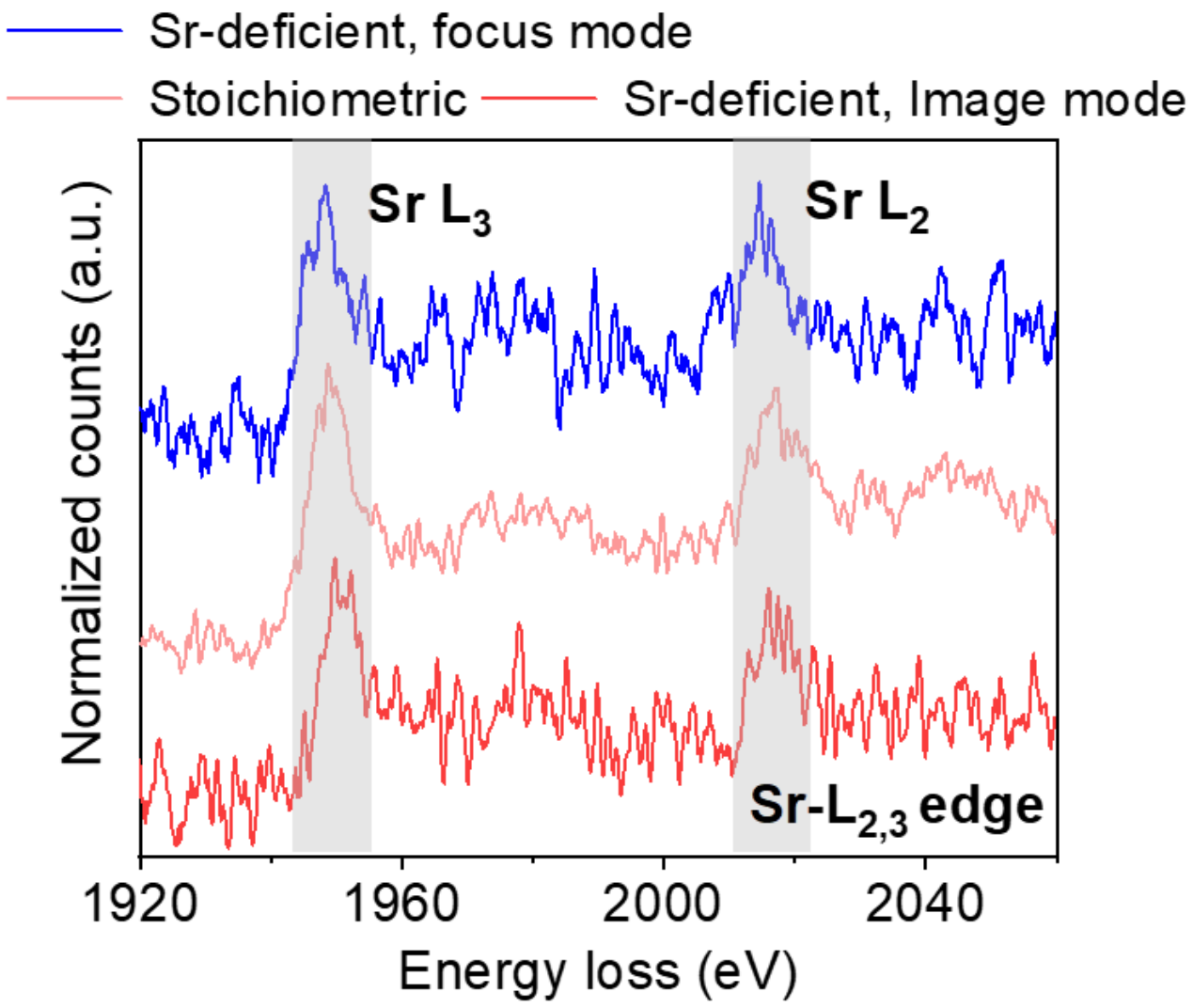

**Figure S6. Normalized Sr $L_{2,3}$-edge EELS spectra of $SrCuO_2$ thin films grown in focus mode (Sr-deficient; blue), image mode (nearly stoichiometric; pink), and image mode (Sr-deficient; red).** The spectra are vertically offset for clarity.

# Section S7. Electrical transport measurement geometry

Figure S7 illustrates the four-probe Au electrode configuration used for electrical transport measurements of the $SrCuO_2$ thin films. A current $I$ was applied through the outer electrodes ($I^+$ and $I^-$), while the longitudinal voltage drop $V_{xx}$ was measured between the inner voltage electrodes ($V^+$ and $V^-$). The longitudinal resistance was calculated as $R = V_{xx}/I$, and the resistivity was obtained using the rectangular film geometry:

$$\rho = (\frac{Wt}{L})(\frac{V_{xx}}{I}) \tag{S12}$$

where $W$ is the film width perpendicular to the current direction, $t$ is the film thickness, and $L$ is the center-to-center spacing between the voltage electrodes.

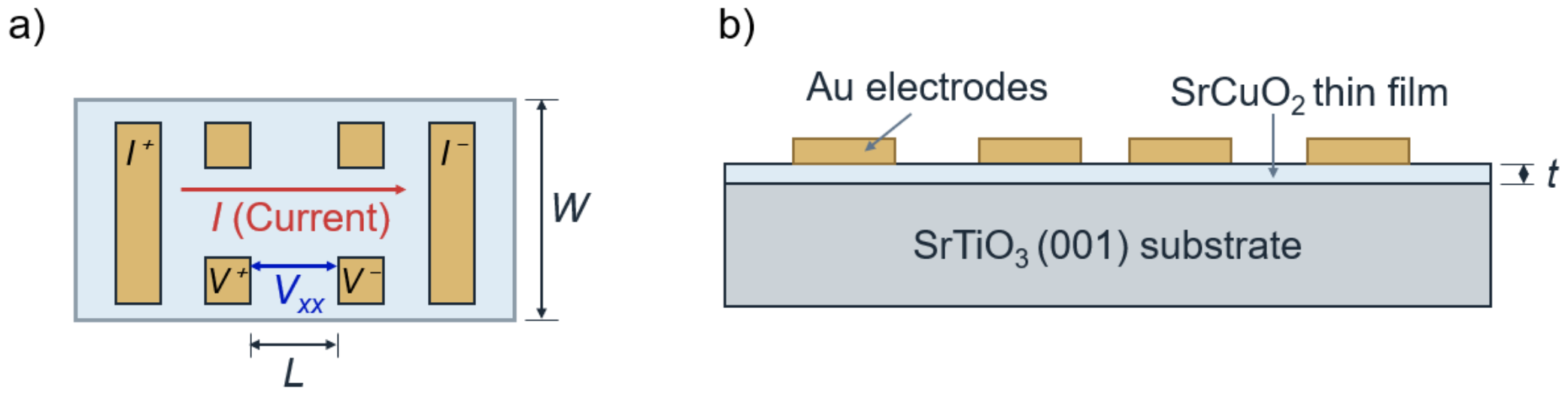

**Figure S7. Schematic of the four-probe electrical transport measurement geometry**. a) Top view of the Au electrode configuration, showing the current $I$, voltage electrodes $V$, voltage-probe spacing $L$, and film width $W$. b) Cross-sectional view of the $SrCuO_2$ thin film on $SrTiO_3$ (001), showing the film thickness $t$.